\documentclass[%
 reprint,
superscriptaddress,
nofootinbib,
nobibnotes,
amsmath,amssymb,
aps,
pra,
]{revtex4-2}

\usepackage{graphicx}
\usepackage{dcolumn}
\usepackage{bm}
\usepackage{siunitx}

\usepackage[caption=false, position=top]{subfig}
\usepackage{hyperref}
\hypersetup{
    colorlinks = true,
    linkcolor = blue
    }
\usepackage[
        capitalize,
        nameinlink,
    ]
    {cleveref}

\usepackage{amsmath,amssymb,mathtools,mathrsfs}
\usepackage{amsthm}
\usepackage{braket}
\usepackage{bm}
\usepackage{bbm}

\newcommand{\Tr}{\operatorname{Tr}}
\newcommand{\id}{\mathbb I}
\newcommand{\TC}{\mathcal T_{\mathcal C}}
\newcommand{\RB}{\mathrm{RB}}
\newcommand{\ketbra}[2]{\ket{#1}\!\!\bra{#2}}  
\newcommand{\dbraket}[1]{\langle \! \langle #1 \rangle \! \rangle}

\renewcommand{\Im}{\operatorname{Im}}
\renewcommand{\Re}{\operatorname{Re}}
\newcommand{\DD}{\mathsf{DD}}
\newcommand{\env}{\mathrm{env}}
\DeclareMathOperator{\spec}{\operatorname{spec}}

\newtheorem{lemma}{Lemma}
\newtheorem{proposition}{Proposition}
\newtheorem{theorem}{Theorem}
\newtheorem{corollary}{Corollary}

\usepackage{tikz}
\usetikzlibrary{shapes.geometric,arrows,positioning}
\usetikzlibrary{backgrounds}
\pgfdeclarelayer{background}
\pgfdeclarelayer{edgelayer}
\pgfdeclarelayer{nodelayer}
\pgfsetlayers{background,edgelayer,nodelayer,main}
\tikzstyle{none}=[]
\usetikzlibrary{decorations.pathreplacing}
\usetikzlibrary{circuits.ee.IEC}

\tikzstyle{smallsize}=[font={\small}]
\tikzstyle{footnotesize}=[font={\footnotesize}]
\tikzstyle{largesize}=[font={\large}]
\tikzstyle{hugesize}=[font={\huge}]
\tikzstyle{box_blue}=[rounded corners=0.7mm, fill={rgb,255: red,174; green,203; blue,250}, draw={black!90}, shape=rectangle, inner sep=0ex, minimum height=7mm, minimum width=7mm, line width=0.2mm]
\tikzstyle{box_violet}=[rounded corners=0.7mm, fill={rgb,255: red,215; green,174; blue,251}, draw={black!90}, shape=rectangle, inner sep=0ex, minimum height=7mm, minimum width=7mm, line width=0.2mm]
\tikzstyle{box_yellow}=[rounded corners=0.7mm, fill={rgb,255: red,253; green,226; blue,147}, draw={black!90}, shape=rectangle, inner sep=0ex, minimum height=7mm, minimum width=7mm, line width=0.2mm]
\tikzstyle{box_green}=[rounded corners=0.7mm, fill={rgb,255: red,168; green,218; blue,181}, draw={black!90}, shape=rectangle, inner sep=0ex, minimum height=7mm, minimum width=7mm, line width=0.2mm]
\tikzstyle{box_tall_yellow}=[rounded corners=0.7mm, fill={rgb,255: red,253; green,226; blue,147}, draw={black!90}, shape=rectangle, inner sep=0ex, minimum height=17mm, minimum width=7mm, line width=0.2mm]
\tikzstyle{left_triangle_grey}=[rounded corners=0.5mm, isosceles triangle, isosceles triangle apex angle=70, shape border rotate=180, draw={black!90}, fill={rgb,255: red,232; green,234; blue,237}, inner sep=0mm, minimum width=7.5mm, line width=0.2mm, font=\small]
\tikzstyle{left_triangle_green}=[rounded corners=0.5mm, isosceles triangle, isosceles triangle apex angle=70, shape border rotate=180, draw={black!90}, fill={rgb,255: red,168; green,218; blue,181}, inner sep=0mm, minimum width=7.5mm, line width=0.2mm, font=\small]
\tikzstyle{right_triangle_grey}=[rounded corners=0.5mm, isosceles triangle, isosceles triangle apex angle=70, shape border rotate=0, draw={black!90}, fill={rgb,255: red,232; green,234; blue,237}, inner sep=0mm, minimum width=7.5mm, line width=0.2mm, font=\small]
\tikzstyle{traceout}=[shape=ground IEC, draw={black!90}, minimum width=1mm, minimum height=4mm, inner sep=0pt, line width=0.2mm]

\tikzstyle{thick-dotted}=[draw=black, fill=none, thick, dotted, -]
\tikzstyle{qwire}=[draw={black!90}, fill=none, line width=0.2mm, -]
\tikzstyle{qwire-dotted}=[draw={black!90}, fill=none, line width=0.25mm, densely dotted, -]
\tikzstyle{cwire}=[draw=black!90, fill=none, line width=0.2mm, double=white, double distance=0.4mm, -]

\newcommand{\tikzbox}[2][1]{%
  \vcenter{%
    \kern1mm
    \hbox{\scalebox{#1}{\ignorespaces#2\unskip}}%
    \kern1mm
  }%
}

\begin{document}


\title{Randomized Benchmarking as Environmental Memory Spectroscopy}

\author{John F. Kam}\email{john.kam@monash.edu}
\affiliation{School of Physics and Astronomy, Monash University, Clayton, VIC 3168, Australia}
\affiliation{Quantum Innovation Centre (Q.InC), Agency for Science, Technology and Research (A*STAR), 4 Fusionopolis Way, Kinesis, 138635 Singapore}

\author{Abhinash Kumar Roy}\email{abhinash\_roy@sutd.edu.sg}
\affiliation{Science, Mathematics and Technology Cluster, Singapore University of Technology and Design, 8 Somapah Road, 487372 Singapore}
\affiliation{Centre for Quantum Technologies, National University of Singapore, 3 Science Drive 2, 117543 Singapore}

\author{Varun Srivastava}
\affiliation{School of Mathematical and Physical Sciences, Macquarie University, Sydney, NSW 2109, Australia}

\author{Alexei Gilchrist}
\affiliation{School of Mathematical and Physical Sciences, Macquarie University, Sydney, NSW 2109, Australia}

\author{Kavan Modi}\email{kavan@quantumlah.org}
\affiliation{Science, Mathematics and Technology Cluster, Singapore University of Technology and Design, 8 Somapah Road, 487372 Singapore}
\affiliation{Centre for Quantum Technologies, National University of Singapore, 3 Science Drive 2, 117543 Singapore}

\date{\today}

\begin{abstract}
By looking beyond oscillations in randomized benchmarking decays, we reveal an unbounded separation between classical and quantum memory resources. Although we prove that Clifford averaging classicalizes any gate-independent noise process---establishing a no-go for unconditionally certifying quantum memory---reproducing the decays generated by a single environmental qubit with a time-independent classical model can require arbitrarily many states. By characterizing the decay modes accessible to finite classical memory, we turn an oscillation's frequency and damping into a sharp memory lower bound without assuming a microscopic noise model. In realistic spectator-spin simulations, blind fitting of a \(1.4\%\) oscillation recovers bounds approaching \(30\) classical states despite finite sampling, SPAM, and gate-dependent errors. Comparisons with memoryless control errors and multi-level leakage illustrate how these bounds can diagnose coherent memory beyond the computational subspace, recasting randomized benchmarking as environmental memory spectroscopy.
\end{abstract}

\maketitle

\section{Introduction}
Randomized benchmarking (RB) is a workhorse protocol for characterizing quantum processors, using random gate sequences to reduce Markovian gate errors to a single exponential decay of the average sequence fidelity (ASF)~\cite{emersonScalableNoiseEstimation2005,knillRandomizedBenchmarkingQuantum2008,magesanScalableRobustRandomized2011,helsenGeneralFrameworkRandomized2022}. Yet RB is routinely applied where this assumption fails, from physical devices exhibiting temporally correlated noise~\cite{fogartyNonexponentialFidelityDecay2015,mavadiaExperimentalQuantumVerification2018,burnettDecoherenceBenchmarkingSuperconducting2019,whiteDemonstrationNonMarkovianProcess2020} to logical RB~\cite{combesLogicalRandomizedBenchmarking2017}, where syndrome measurements and decoding can induce emergent memory~\cite{ceasuraNonExponentialBehaviourLogical2022,ziyadEmergentNonMarkovianityLogical2025}.

Although relaxing Markovian assumptions in RB has been studied extensively, prior work has focused predominantly on the forward problem of predicting how a prescribed noise process shapes the ASF, revealing non-exponential, power-law, and oscillatory patterns~\cite{epsteinInvestigatingLimitsRandomized2014,fogartyNonexponentialFidelityDecay2015,ballEffectNoiseCorrelations2016,fongRandomizedBenchmarkingCorrelated2017,qiRandomizedBenchmarkingPresence2021,figueroa-romeroRandomizedBenchmarkingNonMarkovian2021,figueroa-romeroGeneralFrameworkRandomized2022,brillantRandomizedBenchmarkingNonMarkovian2025,gandhariQuantumNonMarkovianNoise2026}. By contrast, the inverse problem of inferring the noise structure from observed decays is less understood, with existing methods either restricting the class of physical models~\cite{fogartyNonexponentialFidelityDecay2015,qiRandomizedBenchmarkingPresence2021,zhangLearningForecastingOpen2025a,brillantRandomizedBenchmarkingNonMarkovian2025,srivastavaBlindSpotsRandomized2026} or relying on protocols or information beyond the sequence-averaged fidelity~\cite{ballEffectNoiseCorrelations2016,pollockNonMarkovianQuantumProcesses2018,edmundsDynamicallyCorrectedGates2020,whiteDemonstrationNonMarkovianProcess2020,giarmatziWitnessingQuantumMemory2021,vieiraWitnessingEnvironmentDimension2024,figueroa-romeroOperationalMarkovianizationRandomized2024}.

What standard RB decay curves alone can rigorously establish---or fundamentally miss---about the underlying noise dynamics remains open. Non-exponential and non-monotonic decays have been attributed to non-Markovianity~\cite{figueroa-romeroRandomizedBenchmarkingNonMarkovian2021,srivastavaBlindSpotsRandomized2026}, gate-dependent noise~\cite{wallmanRandomizedBenchmarkingGatedependent2018,merkelRandomizedBenchmarkingConvolution2021}, and leakage or other structured errors~\cite{epsteinInvestigatingLimitsRandomized2014,helsenGeneralFrameworkRandomized2022}. It remains unclear whether the ASF alone can distinguish competing noise mechanisms---in particular, whether it can separate quantum memory from classical temporal correlations~\cite{giarmatziWitnessingQuantumMemory2021,tarantoCharacterisingHierarchyMultitime2024,goswamiHamiltonianCharacterizationMultitime2025}, or what it can reveal about environmental complexity~\cite{wolfAssessingQuantumDimensionality2009,guQuantumMechanicsCan2012}.

Here, we show that standard RB can distinguish quantum non-Markovian noise from classical memory of bounded size. Specifically, a single environmental qubit can generate RB decays whose exact reproduction by a time-independent classical model requires arbitrarily many latent states. This separation is striking because, as we also establish, Clifford averaging eliminates all quantum memory from the effective multitime noise process. Under gate-independent noise, the twirled process reduces to a classical mixture of depolarizing-channel sequences, regardless of the underlying system--environment coupling. Thus, although the ASF alone cannot unconditionally certify quantum memory, it can expose an unbounded separation between the classical and quantum memory resources needed to reproduce the observed dynamics.

We obtain this separation by showing that, under time-independent noise, RB probes the spectrum of an environmental transfer operator. From this operator, we derive the exact necessary and sufficient condition for the ASF to remain strictly exponential across all initial environment states, characterizing precisely when environmental memory is invisible to RB~\cite{srivastavaBlindSpotsRandomized2026}. We further prove that the eigenvalues attainable by a \(D\)-state classical memory are governed by the Karpelevi\v{c} region of stochastic matrices~\cite{karpelevichCharacteristicRootsMatrices1951,itoNewStatementTheorem1997}. Consequently, the frequency and damping of a single oscillatory mode in the ASF furnish a sharp lower bound on the classical memory required to reproduce the observed decay, without any prior knowledge of the microscopic noise model.

Resolving this separation in practice poses a fundamental experimental challenge. In our analytical construction, the oscillatory amplitude in the ASF vanishes as the classical memory requirement diverges, rendering the decay increasingly indistinguishable from a single exponential. Nevertheless, substantial separations remain experimentally accessible. Through blind spectral fitting of a simulated spectator-spin model~\cite{figueroa-romeroRandomizedBenchmarkingNonMarkovian2021}, we demonstrate that an oscillatory contribution of just \(1.4\%\) suffices to recover memory bounds approaching \(30\) classical states even under finite sampling, state-preparation and measurement (SPAM) errors, and native-pulse gate dependence~[\cref{fig:pedro-model}]. Importantly, oscillations in RB decays can also arise from imperfect control or leakage. Across representative memoryless gate-dependent models and single-level or incoherent leakage, the exact spectral bound does not exceed the visible mode count; by contrast, coherent multi-level leakage preserves internal coherence untouched by the twirl and acts as an effective coherent memory, generating a large separation unless dephased~[\cref{fig:comparison}]. Our approach thus provides an experimental diagnostic that helps distinguish coherent memory beyond the computational subspace---whether from an external environment or coherent multi-level leakage---from memoryless control errors using standard RB data alone.

\section{Memory classicalization}
\begin{figure}[t]
    \centering
    \begin{equation*}
        \begin{aligned}
            \raisebox{17pt}[0pt][0pt]{\rlap{\small (a)}}\hphantom{{=}\ }
            &\mathbb{E}_{\vec{\!\,\mathcal{C}}} \!
            \left[
            \tikzbox[0.83]{\begin{tikzpicture}
	\begin{pgfonlayer}{nodelayer}
		\node [style={left_triangle_grey}] (0) at (0, 0) {\(\rho_S\)};
		\node [style={box_tall_yellow}] (1) at (1.85, 0.5) {\(\Lambda_1\)};
		\node [style={box_blue}] (2) at (0.85, 0) {\(\mathcal{C}_1\)};
		\node [style={box_blue}] (3) at (3.475, 0) {\(\mathcal{C}_m\)};
		\node [style={box_tall_yellow}] (4) at (4.475, 0.5) {\(\Lambda_m\)};
		\node [style={box_blue}] (5) at (5.475, 0) {\(\mathcal{C}_{\mathrm{inv}}\)};
		\node [style={right_triangle_grey}] (6) at (6.325, 0) {\(M\)};
		\node [style={left_triangle_green}] (7) at (1, 1) {\(\rho_E\)};
		\node [style=none] (8) at (2.475, 0) {};
		\node [style=none] (9) at (2.85, 0) {};
		\node [style=none] (10) at (2.475, 1) {};
		\node [style=none] (11) at (2.85, 1) {};
		\node [style=traceout] (12) at (5.2, 1) {};
	\end{pgfonlayer}
	\begin{pgfonlayer}{edgelayer}
		\draw [style=qwire, in=180, out=0] (0) to (2);
		\draw [style=qwire] (3) to (5);
		\draw [style=qwire] (5) to (6);
		\draw [style=qwire] (9.center) to (3);
		\draw [style=qwire] (8.center) to (2);
		\draw [style=qwire-dotted] (8.center) to (9.center);
		\draw [style=qwire] (10.center) to (7);
		\draw [style=qwire-dotted] (10.center) to (11.center);
		\draw [style=qwire] (11.center) to (12);
	\end{pgfonlayer}
\end{tikzpicture}}
            \right]
            \\
            \raisebox{17pt}[0pt][0pt]{\rlap{\small (b)}}{=}\
            &\mathbb{E}_{\vec{\!\,\mathcal{G}}} \!
            \left[
            \tikzbox[0.83]{\begin{tikzpicture}
	\begin{pgfonlayer}{nodelayer}
		\node [style={left_triangle_grey}] (0) at (0, 0) {\(\rho_S\)};
		\node [style={box_tall_yellow}] (1) at (1.85, 0.5) {\(\Lambda_1\)};
		\node [style={box_violet}] (2) at (0.85, 0) {\(\mathcal{G}_1\)};
		\node [style={box_violet}] (3) at (4.475, 0) {\(\mathcal{G}_m\)};
		\node [style={box_tall_yellow}] (4) at (5.475, 0.5) {\(\Lambda_m\)};
		\node [style={box_violet}] (5) at (6.475, 0) {\(\mathcal{G}_m^\dagger\)};
		\node [style={right_triangle_grey}] (6) at (7.325, 0) {\(M\)};
		\node [style={left_triangle_green}] (7) at (1, 1) {\(\rho_E\)};
		\node [style=none] (8) at (3.475, 0) {};
		\node [style=none] (9) at (3.85, 0) {};
		\node [style=none] (10) at (3.475, 1) {};
		\node [style=none] (11) at (3.85, 1) {};
		\node [style=traceout] (12) at (6.2, 1) {};
		\node [style={box_violet}] (13) at (2.85, 0) {\(\mathcal{G}_1^\dagger\)};
	\end{pgfonlayer}
	\begin{pgfonlayer}{edgelayer}
		\draw [style=qwire, in=180, out=0] (0) to (2);
		\draw [style=qwire] (3) to (5);
		\draw [style=qwire] (5) to (6);
		\draw [style=qwire] (9.center) to (3);
		\draw [style=qwire] (8.center) to (2);
		\draw [style=qwire-dotted] (8.center) to (9.center);
		\draw [style=qwire] (10.center) to (7);
		\draw [style=qwire-dotted] (10.center) to (11.center);
		\draw [style=qwire] (11.center) to (12);
	\end{pgfonlayer}
\end{tikzpicture}}
            \right]
            \\[3pt]
            \raisebox{22pt}[0pt][0pt]{\rlap{\small (c)}}{=}\
            &\tikzbox[0.83]{\begin{tikzpicture}
	\begin{pgfonlayer}{nodelayer}
		\node [style={left_triangle_grey}] (0) at (0, 0) {\(\rho_S\)};
		\node [style={right_triangle_grey}] (6) at (3.25, 0) {\(M\)};
		\node [style={left_triangle_green}] (7) at (0, 1) {\(\rho_E\)};
		\node [style=none] (8) at (1.45, 0) {};
		\node [style=none] (9) at (1.8, 0) {};
		\node [style=none] (10) at (1.45, 1) {};
		\node [style=none] (11) at (1.8, 1) {};
		\node [style=traceout] (12) at (3.125, 1) {};
		\node [style={box_green}] (13) at (0.85, 1) {\(\mathcal{E}_{x_1}^{(1)}\)};
		\node [style={box_green}] (14) at (2.4, 1) {\(\mathcal{E}_{x_m}^{(m)}\)};
		\node [style={box_yellow}] (15) at (0.85, 0) {\(\mathcal{D}_{x_1}\)};
		\node [style={box_yellow}] (16) at (2.4, 0) {\(\mathcal{D}_{x_m}\)};
	\end{pgfonlayer}
	\begin{pgfonlayer}{edgelayer}
		\draw [style=qwire-dotted] (8.center) to (9.center);
		\draw [style=qwire] (10.center) to (7);
		\draw [style=qwire-dotted] (10.center) to (11.center);
		\draw [style=qwire] (11.center) to (12);
		\draw [style=qwire] (6) to (16);
		\draw [style=qwire] (16) to (9.center);
		\draw [style=qwire, in=360, out=180] (8.center) to (15);
		\draw [style=qwire] (15) to (0);
		\draw [style=cwire] (14) to (16);
		\draw [style=cwire] (13) to (15);
	\end{pgfonlayer}
\end{tikzpicture}}
            \; \raisebox{22pt}[0pt][0pt]{\rlap{\small (d)}}{=} \;
            \sum_{\vec x} \gamma_{\vec x} \!
            \left[
            \tikzbox[0.83]{\begin{tikzpicture}
	\begin{pgfonlayer}{nodelayer}
		\node [style={left_triangle_grey}] (0) at (0, 0) {\(\rho_S\)};
		\node [style={right_triangle_grey}] (1) at (3.25, 0) {\(M\)};
		\node [style=none] (3) at (1.45, 0) {};
		\node [style=none] (4) at (1.8, 0) {};
		\node [style={box_yellow}] (10) at (0.85, 0) {\(\mathcal{D}_{x_1}\)};
		\node [style={box_yellow}] (11) at (2.4, 0) {\(\mathcal{D}_{x_m}\)};
	\end{pgfonlayer}
	\begin{pgfonlayer}{edgelayer}
		\draw [style=qwire-dotted] (3.center) to (4.center);
		\draw [style=qwire] (1) to (11);
		\draw [style=qwire] (11) to (4.center);
		\draw [style=qwire, in=360, out=180] (3.center) to (10);
		\draw [style=qwire] (10) to (0);
	\end{pgfonlayer}
\end{tikzpicture}}
            \right]
        \end{aligned}
    \end{equation*}
    \caption{Memory classicalization under Clifford RB. (a)~Clifford RB circuit with gate-independent joint \(SE\) noise maps \(\Lambda_j\); local preparation and readout errors are absorbed into \(\rho_S\) and \(M\), respectively. (b)~Transforming to the cumulative-Clifford frame \(\mathcal{G}_j = \mathcal{C}_j \circ \dots \circ \mathcal{C}_1\) independently twirls each \(\Lambda_j\) on \(S\). (c)~Each twirled step decomposes into an extremal depolarizing channel \(\mathcal{D}_{x_j}\) on \(S\) and a CP map \(\mathcal{E}_{x_j}^{(j)}\) on \(E\); double vertical lines denote classical correlation summed over \(x_j \in \{0, 1\}\). (d)~Tracing out \(E\) yields a classical mixture of extremal depolarizing sequences with weights \(\gamma_{\vec{x}}\).}
    \label{fig:nm-rb}
\end{figure}
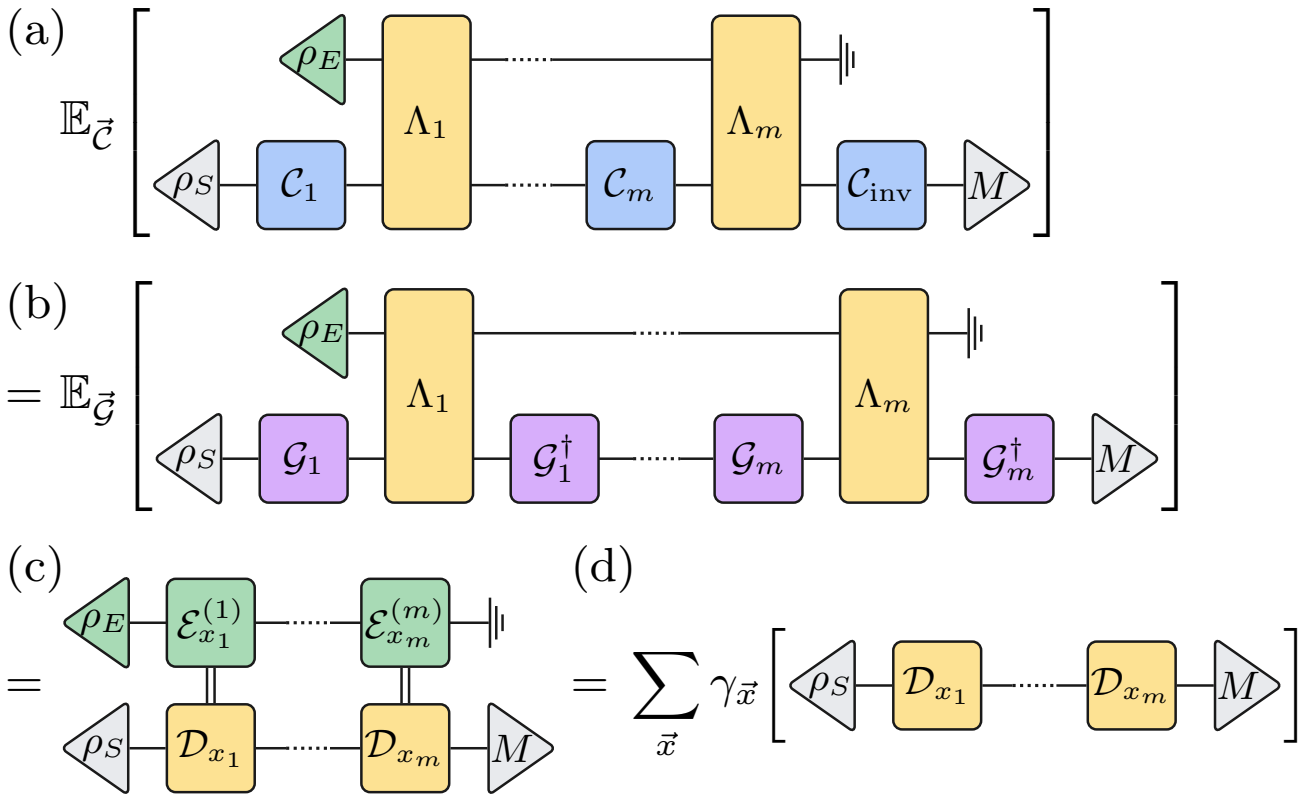

We begin by formalizing the non-Markovian RB setting. Consider an \(n\)-qubit system \(S\) of dimension \(d=2^n\) and an environment \(E\) of unrestricted dimension. An RB sequence applies \(m\) independent, uniformly random Clifford gates to \(S\), followed by the ideal inverse of their product~[\cref{fig:nm-rb}(a)]. Each random gate is followed by a gate-independent, completely positive and trace-preserving (CPTP) map \(\Lambda_j\) on \(SE\), allowing for arbitrary temporal correlations through \(E\) and time-dependence via \(j\). We assume an initial product state \(\rho_S \otimes \rho_E\) and a final system-only POVM effect \(M\). Local state-preparation and measurement errors are absorbed into \(\rho_S\) and \(M\), respectively. The ASF is
\begin{equation}
    F_m = B + Af_m,
    \quad
    B = \frac{\Tr M}{d},
    \quad
    A = \Tr [M(\rho_S - \id/d)],
    \label{eq:asf}
\end{equation}
with \(f_0 = 1\). A general treatment of correlated boundaries is given in~\cref{subsec:app-correlated-boundaries}.

Averaging a system noise channel over the Clifford group, a unitary \(2\)-design~\cite{dankertExactApproximateUnitary2009}, yields a depolarizing channel with parameter \(\lambda \in [-(d^2-1)^{-1}, 1]\). Time-independent Markovian noise gives the standard exponential form \(f_m = \lambda^m\). Every depolarizing channel is a convex mixture of the two extremal channels
\begin{equation}
    \mathcal{D}_0[\rho] = \rho,
    \qquad
    \mathcal{D}_1[\rho] = \frac{d\Tr(\rho)\id - \rho}{d^2 - 1},
\end{equation}
where \(\mathcal{D}_0\) is the identity channel and \(\mathcal{D}_1\) applies a uniformly random nonidentity Pauli. Every traceless operator \(X\) is an eigenoperator of both channels: \(\mathcal{D}_x[X] = \eta_x X\), with \(\eta_0 = 1\) and \(\eta_1 = -(d^2-1)^{-1}\).

To extend this description to non-Markovian noise, we work in the Choi representation. Defining orthogonal projectors
\begin{equation}
    \mathcal B_0 \coloneq \Phi,
    \qquad
    \mathcal B_1 \coloneq \id-\Phi,
    \qquad
    \Phi \coloneq \frac{1}{d} \sum_{a,b=0}^{d-1} \ketbra{aa}{bb},
\end{equation}
the two extremal channels \(\mathcal{D}_x\) have normalized Choi states \(\widehat{\mathcal B}_x = \mathcal B_x / \Tr \mathcal B_x\).

Multitime processes likewise admit a Choi representation~\cite{chiribellaTheoreticalFrameworkQuantum2009,pollockNonMarkovianQuantumProcesses2018,milzQuantumStochasticProcesses2021}. Let \(\widetilde{\Upsilon}_m\) denote the normalized Choi operator of the bulk noise process, with the initial environment state \(\rho_E\) fixed, the final environment traced out, and \(m\) system input--output pairs left open~[\cref{fig:nm-rb}(a)]. It is a positive, trace-one operator acting on \(\bigotimes_{j=1}^{m} (\mathcal{H}_{\mathrm{S}_\mathrm{in}}^{(j)} \otimes \mathcal{H}_{\mathrm{S}_\mathrm{out}}^{(j)})\) with each input and output subsystem of dimension \(d\). For a Markovian process, i.e., a memoryless sequence of CPTP maps, \(\widetilde{\Upsilon}_m\) factorizes into a tensor product of the normalized Choi states of the individual system channels~\cite{pollockOperationalMarkovCondition2018}.

Writing \(\mathcal{C}_j\) for the random gate at step \(j\), the cumulative Cliffords \(\mathcal{G}_j = \mathcal{C}_j \circ \dots \circ \mathcal{C}_1\) are independent and uniform~[\cref{fig:nm-rb}(b)]. In the frame of ideal controls, RB averaging therefore twirls each input--output pair independently. We denote this multitime map, or \emph{superprocess}, by
\begin{equation}
    \TC^{(m)} \coloneq \TC^{\otimes m},
    \qquad
    \TC[X] \coloneq \mathbb{E}_C[(C^* \otimes C)X(C^\top \otimes C^\dagger)].
    \label{eq:choi-twirl}
\end{equation}
Here, \(\mathbb E_C\) denotes the average over uniformly sampled Clifford unitaries \(C\).

Let \(\vec x = (x_1,\dots,x_m) \in \{0,1\}^m\) denote a history of depolarizing labels, specifying the applied sequence of extremal channels \(\mathcal{D}_{x_1},\dots,\mathcal{D}_{x_m}\). The following theorem characterizes the resulting process.

\begin{theorem}[Memory classicalization]
    The multitime Clifford twirl projects a general process onto a convex mixture of sequences of extremal depolarizing channels,
    \begin{equation}
        \begin{aligned}
            \TC^{(m)}[\widetilde{\Upsilon}_m]
            &= \sum_{\vec{x}\in\{0,1\}^m}
            \gamma_{\vec x}
            \bigotimes_{j=1}^m\widehat{\mathcal B}_{x_j}^{(j)},
            \\
            \gamma_{\vec x}
            &=
            \Tr \Bigg[
                \Bigg(
                    \bigotimes_{j=1}^m \mathcal{B}^{(j)}_{x_j}
                \Bigg)
                \widetilde{\Upsilon}_m
            \Bigg].
        \end{aligned}
        \label{eq:memory-classicalization}
    \end{equation}
    The weights form a classical stochastic process consistent across sequence lengths, \(\gamma_{\vec x} \ge 0\), \(\sum_{\vec x} \gamma_{\vec x} = 1\), and \(\sum_{x_m} \gamma_{x_1,\dots,x_m} = \gamma_{x_1,\dots,x_{m-1}}\).
    \label{thm:memory-classicalization}
\end{theorem}
A proof is provided in~\cref{sec:app-classicalization}. Temporal correlations in the twirled process are therefore entirely encoded in the joint weights \(\gamma_{\vec x}\)~[\cref{fig:nm-rb}(c)--(d)]. Such convex mixtures of products of CPTP channel Choi states are \emph{process-separable}, also called \emph{classical common cause} processes~\cite{goswamiHamiltonianCharacterizationMultitime2025}, and form a subclass of broader classical memory processes~\cite{tarantoCharacterisingHierarchyMultitime2024}. Furthermore, the twirled process belongs to a subclass of \emph{spatiotemporal Pauli processes}~\cite{kamSpatiotemporalPauliProcesses2026} with uniform probabilities over nonidentity Pauli errors. The consistency condition for \(\gamma_{\vec x}\) ensures the label distributions admit a shared classical realization for all sequence lengths. The labels can then be generated sequentially by a classical model whose latent state (of generally unbounded size) evolves between steps.

In the ideal-control frame, the ASF is obtained by contracting the twirled process with the preparation \(\rho_S\), identity channels at every intermediate intervention slot, and measurement effect \(M\)~[\cref{fig:nm-rb}(d)]. Equivalently, \(f_m\) is the expectation of the product of depolarizing eigenvalues along a history \(\vec x\), averaged over the distribution \(\gamma_{\vec x}\),
\begin{equation}
    f_m
    =
    \mathbb{E}_\gamma\Bigg[\prod_{j=1}^m\eta_{x_j}\Bigg]
    \coloneq
    \sum_{\vec x} \gamma_{\vec x}
    \prod_{j=1}^m \eta_{x_j}.
    \label{eq:expectation-product}
\end{equation}
Independent, identically distributed labels recover \(f_m = \lambda^m\), where \(\lambda = \mathbb{E}_\gamma[\eta_x]\). Temporal correlations or time-dependence can produce non-exponential behavior, while retaining a classical explanation. Since the same classical model reproduces the ASF at every sequence length, we obtain the following consequence under the stated assumptions.

\begin{corollary}[No-go for quantum memory certification]
    For every process, there exists a process-separable counterpart with the same ASF for all sequence lengths and all system preparations and measurements. Consequently, the ASF alone cannot certify quantum memory against unrestricted classical memory.
    \label[corollary]{cor:quantum-memory-no-go}
\end{corollary}

\section{Memory visibility under RB}
Although \cref{cor:quantum-memory-no-go} precludes certifying quantum memory unconditionally, the ASF can still expose---or completely conceal---environmental memory. To determine what information about the memory survives Clifford averaging, we specialize to a finite-dimensional environment \(E\) and time-independent joint dynamics \(\Lambda_j = \Lambda\) on \(SE\), allowing quasistatic fluctuations of the initial environment state across runs via \(\rho_E\). We also note that time-dependence of \(\Lambda_j\) is not synonymous with what is commonly termed drift. For instance, slowly varying error rates driven by a precessing spectator are capturable by a time-independent \(\Lambda\). Applying the Clifford twirl on \(S\) to \(\Lambda\) yields the decomposition~[cf.~\cref{fig:nm-rb}(c)]
\begin{equation}
    \overline{\Lambda} = \sum_x \mathcal{D}_x \otimes \mathcal{E}_x,
\end{equation}
where each \(\mathcal{E}_x\) is CP and \(\mathcal{E}_\env \coloneq \mathcal{E}_0 + \mathcal{E}_1\) is CPTP and describes the reduced dynamics on \(E\) in the twirled process. The trajectory weights in \cref{eq:memory-classicalization} are equivalently obtained by successively applying the corresponding CP maps and taking the trace,
\begin{equation}
    \gamma_{x_1,\dots,x_m} = \Tr(\mathcal{E}_{x_m} \circ \dots \circ \mathcal{E}_{x_1}[\rho_E]).
    \label{eq:weights-composition}
\end{equation}

Weighting the CP maps by their corresponding depolarizing eigenvalues gives the RB transfer map, or \emph{quality map}~\cite{figueroa-romeroRandomizedBenchmarkingNonMarkovian2021,figueroa-romeroGeneralFrameworkRandomized2022},
\begin{equation}
    \mathcal{E}_\RB \coloneq \sum_x \eta_x \mathcal{E}_x = \mathcal{E}_0 - \frac{1}{d^2-1} \mathcal{E}_1,
    \label{eq:rb-transfer-map}
\end{equation}
which need not be CP. Substituting \cref{eq:weights-composition} into \cref{eq:expectation-product} and using the definition in \cref{eq:rb-transfer-map} gives
\begin{equation}
    f_m
    =
    \Tr(\mathcal{E}_\RB^{\circ m}[\rho_E]).
    \label{eq:rb-transfer-powers}
\end{equation}

Using the Hilbert--Schmidt adjoint, \cref{eq:rb-transfer-powers} reads \(f_m(\rho_E) = \Tr((\mathcal{E}^\dagger_\RB)^{\circ m}[\id_E] \rho_E)\). The one-step probability of applying \(\mathcal{D}_1\) is then \(\Tr(\mathcal{E}_1 [\rho_E]) = \Tr(\mathcal{E}^\dagger_1[\id_E] \rho_E)\). This leads to a necessary and sufficient condition for when RB is blind to memory.

\begin{proposition}[Exact memory visibility condition]
    The ASF decay has the single-exponential form \(f_m = \lambda^m\) for every initial environment state \(\rho_E\) if and only if
    \begin{equation}
        \mathcal{E}_1^\dagger [\id_E] = c \id_E,
        \qquad
        c \in [0,1].
        \label{eq:rb-blindness}
    \end{equation}
    \label{prop:rb-blindness}
\end{proposition}

\begin{proof}
    Since \(\mathcal{E}_0 + \mathcal{E}_1\) is TP, \(\mathcal{E}_0^\dagger[\id_E] + \mathcal{E}_1^\dagger[\id_E] = \id_E\), and thus
    \begin{equation}
            \mathcal{E}^\dagger_\RB[\id_E]
            = \mathcal{E}_0^\dagger[\id_E] + \eta_1 \mathcal{E}_1^\dagger[\id_E]
            = \id_E + (\eta_1 - 1)\mathcal{E}_1^\dagger[\id_E].
    \end{equation}
    If \cref{eq:rb-blindness} holds, then \(\mathcal{E}^\dagger_\RB[\id_E] = [1 + (\eta_1 - 1)c]\id_E\), giving \(f_m(\rho_E) = [1 + (\eta_1 - 1)c]^m\) by iteration.

    Conversely, suppose every initial state \(\rho\) results in a single exponential. Then \(f_2(\rho) = f_1(\rho)^2\) for every \(\rho\). And since \(f_1\) and \(f_2\) are affine, any two states \(\rho, \sigma\) satisfy
    \begin{equation}
        0
        =
        f_2\left(\frac{\rho + \sigma}{2}\right) - f_1\left(\frac{\rho + \sigma}{2}\right)^2
        =
        \frac{1}{4}\left[f_1(\rho) - f_1(\sigma)\right]^2.
    \end{equation}
    Thus, \(f_1(\rho_E)\), and hence \(\Tr(\mathcal{E}_1^\dagger[\id_E]\rho_E)\), are independent of \(\rho_E\). It follows that \(\mathcal{E}^\dagger_1[\id_E] = c \id_E\), where \(c \in [0,1]\) is the branch probability corresponding to applying \(\mathcal{D}_1\).
\end{proof}

This strengthens the commuting-environment sufficient condition of Ref.~\cite{srivastavaBlindSpotsRandomized2026} into a necessary and sufficient criterion for arbitrary repeated joint CPTP dynamics, including noncommuting environments. In fact, \cref{eq:rb-blindness} also implies \(\mathcal{E}_0^\dagger[\id_E] = (1 - c)\id_E\), so by \cref{eq:weights-composition} the twirled bulk process of \cref{thm:memory-classicalization} factorizes into an i.i.d.\ Markovian process.

For a fixed initial environment state \(\rho_E\), the preparation and trace readout determine which modes of \(\mathcal{E}_\RB\) are visible in the decay. In the Liouville representation~\cite{woodTensorNetworksGraphical2015}, \cref{eq:rb-transfer-powers} reads \(f_m = \dbraket{\id_E | \mathbf{E}_\RB^m | \rho_E}\), where \(\mathbf{E}_\RB \in \mathbb{C}^{d_E^2 \times d_E^2}\) is the Liouville matrix of \(\mathcal{E}_\RB\). When \(\mathbf{E}_\RB\) is diagonalizable as \(\mathbf{E}_\RB = \sum_\alpha \lambda_\alpha \Pi_\alpha\), with spectral projectors \(\Pi_\alpha\), this becomes
\begin{equation}
    f_m = \sum_\alpha p_\alpha \lambda_\alpha^m,
    \qquad
    p_\alpha = \dbraket{\id_E | \Pi_\alpha | \rho_E}.
\end{equation}
RB thus probes the visible spectrum of \(\mathbf{E}_\RB\), consisting of eigenvalues (or poles) \(\lambda_\alpha\) with nonzero weights \(\dbraket{\id_E | \Pi_\alpha | \rho_E}\).

\section{Quantum--classical separation}
By \cref{thm:memory-classicalization}, the RB decay always admits a classical realization, yet its visible spectrum constrains how many states a time-independent classical model needs to reproduce it exactly. Concretely, consider a \(D\)-state classical hidden Markov model (HMM) with fixed nonnegative transition matrices \((\mathbf{T}_x)_{ij} = \Pr(i,x|j)\). Here \(j\) and \(i\) denote the current and next states, respectively, and \(x\) labels the depolarizing channel \(\mathcal{D}_x\) applied on \(S\). Summing over \(x\) yields the column-stochastic matrix governing the reduced latent-state dynamics,
\begin{equation}
    \mathbf{T}_\env \coloneq \mathbf{T}_0 + \mathbf{T}_1,
    \qquad
    \mathbf{1}^\top \mathbf{T}_\env = \mathbf{1}^\top.
    \label{eq:classical-reduced-dynamics}
\end{equation}
Analogously to \cref{eq:rb-transfer-map,eq:rb-transfer-powers}, the classical RB transfer matrix and its expression for \(f_m\) are
\begin{equation}
    \mathbf{T}_\RB \coloneq \sum_x \eta_x \mathbf{T}_x,
    \qquad
    f_m = \mathbf{1}^\top \mathbf{T}_\RB^m \bm{\pi},
\end{equation}
where \(\bm{\pi} \ge 0\) is the length-independent initial state distribution, with \(\mathbf{1}^\top\bm{\pi}=1\). Any time-independent \(D\)-state classical memory reduces to this form under Clifford twirling~[\cref{subsec:app-classical-model}], with any internal clock or history register encoded in the latent state.

Because distinct decay modes are linearly independent, every visible decay parameter of \(\vec f \coloneq (f_m)_{m \ge 0}\) must be an eigenvalue of \(\mathbf{T}_\RB\) in any exact realization~[\cref{subsec:app-visible-poles}]. For an \(N\)-state stochastic matrix---such as the reduced dynamics \(\mathbf{T}_\env\) in \cref{eq:classical-reduced-dynamics}---the eigenvalues are confined to a subset of the unit disk known as the \emph{Karpelevi\v{c} region} \(\Theta_N\)~\cite{karpelevichCharacteristicRootsMatrices1951}. Crucially, however, RB does not probe \(\mathbf{T}_\env\) directly, but rather the \emph{signed} transfer matrix \(\mathbf{T}_\RB = \sum_x \eta_x\mathbf{T}_x\), which can contain negative entries. The following theorem establishes the resulting spectral constraints on \(\mathbf{T}_\RB\) for a given classical memory size \(D\).

\begin{theorem}[RB spectral region for classical memory]
    For a system of dimension \(d \ge 2\), let \(\Omega_D\) denote the set of eigenvalues attainable by a \(D\)-state classical RB transfer matrix \(\mathbf{T}_\RB\). Then
	\begin{equation}
        \Omega_D = \Theta_D \quad (D \ge 5),
        \qquad
        \Omega_D \subseteq \Theta_{D+1} \quad (D < 5).
        \label{eq:rb-regions}
    \end{equation}
	For \(d \ge 3\), the equality extends to all \(D \ge 3\). Decay parameters visible in \(f_m = \mathbf{1}^\top \mathbf{T}_\RB^m \bm{\pi}\) are dense in \(\Omega_D\).
	\label{thm:region}
\end{theorem}

This result connects non-Markovian RB modeling to the \emph{positive realization problem}~\cite{andersonNonnegativeRealizationLinear1996,benvenutiTutorialPositiveRealization2004,monrasQuantumLearningClassical2016} and spectral dimension bounds from observable dynamics~\cite{wolfAssessingQuantumDimensionality2009,vieiraWitnessingEnvironmentDimension2024,chruscinskiCorrallingSpectraGenerators2026}. \Cref{thm:region} characterizes individual eigenvalues, whereas jointly realizing all visible poles and weights can still require more states. Moreover, the same \(\Theta_D\) spectral constraint persists for ASF poles under arbitrary fixed correlated boundaries~[\cref{subsec:app-correlated-boundaries}]. We prove \cref{thm:region} via invariant polygons in~\cref{subsec:app-spectral-inclusion}, detail visibility density in~\cref{subsec:app-attainability}, and treat the small-state cases (\(D < 5\)) in~\cref{subsec:app-memory-bounds}.

\begin{figure}[t]
    \centering
    \includegraphics[]{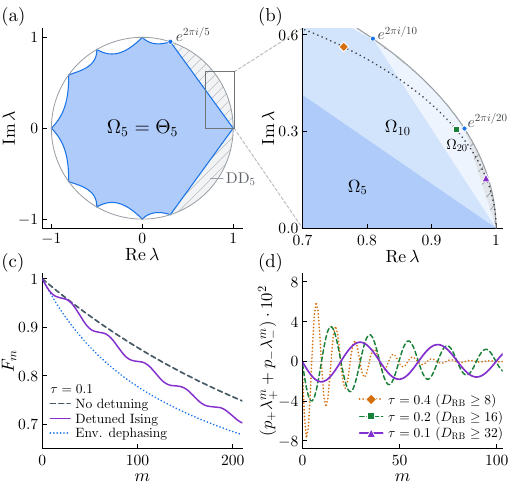}
    \caption{Classical-memory RB spectral regions and single-qubit separation. (a)~Five-state classical RB eigenvalue region \(\Omega_5\), coinciding with the Karpelevi\v{c} region \(\Theta_5\), with the Dmitriev--Dynkin forbidden caps \(\DD_5\) hatched in gray. (b)~Zoom near \(\lambda=1\) comparing the nested regions \(\Omega_5\), \(\Omega_{10}\), \(\Omega_{20}\); the dotted line traces the oscillatory pole \(\lambda_+(\tau)\) for the detuned Ising model in \cref{eq:detuned-ising}. (c)~Exact \(F_m\) at \(\tau = 0.1\) for the detuned Ising model (solid), without the detuning term \(Z_S \otimes I_E\) (dashed), and with post-interaction complete \(Z\)-dephasing on \(E\) (dotted). (d)~Oscillatory contribution to \(f_m\) for various values of \(\tau\).}
    \label{fig:nm-rb-regions}
\end{figure}

Because the Karpelevi\v{c} regions are nested (\(\Theta_N \subseteq \Theta_{N+1}\)), \cref{thm:region} yields a direct lower bound on classical memory complexity. Let \(D_\RB(\vec f)\) denote the minimum latent state count of any time-independent classical realization reproducing \(\vec f\) (with \(D_\RB(\vec f) = \infty\) if none exists). Any visible decay parameter \(\lambda \notin \Theta_N\) with \(N \ge 5\) certifies \(D_\RB(\vec f) \ge N + 1\), extending to \(N \ge 3\) for \(d \ge 3\).

For an explicit analytic bound, we use the Dmitriev--Dynkin inequality~\cite{dmitrievCharacteristicRootsStochastic1946}, which states that every \(\lambda \in \Theta_N\) (\(N \ge 2\)) satisfies
\begin{equation}
    |\Im \lambda| \le (1 - \Re \lambda)\cot(\pi/N).
    \label{eq:dd-inequality}
\end{equation}
Geometrically, the inequality excludes the two circular caps cut off by the chords joining \(1\) to the nearest \(N\)th roots of unity \(e^{\pm 2 \pi i / N}\)~[\cref{fig:nm-rb-regions}(a)]. By \cref{thm:region}, this bound is sharp on \(\Omega_D\) for all \(D \ge 5\), with exact small-state constants for \(D < 5\) provided in~\cref{subsec:app-memory-bounds}. Inverting \cref{eq:dd-inequality} for any nonreal visible decay parameter \(\lambda\) yields
\begin{equation}
    D_\RB(\vec f) \ge \DD(\lambda)
    \coloneq
        \left\lceil
        \frac{\pi}
    {\arctan[(1-\Re\lambda)/|\Im\lambda|]}
    \right\rceil
    \label{eq:classical-certificate}
\end{equation}
whenever \(\DD(\lambda) \ge 6\) (extending to \(\DD(\lambda) \ge 4\) for \(d \ge 3\)). Because \cref{eq:classical-certificate} tests only the chords near \(1\), full-region exclusion (\(\lambda \notin \Theta_N\)) can certify strictly more states at other phases.

A complex-conjugate pair \(\lambda_\pm=re^{\pm i\theta}\) contributes a damped oscillation whose amplitude decays as \(r^m\), with angular frequency \(|\theta|\) per step. Near \(\lambda = 1\), \cref{eq:classical-certificate} becomes large when \(1-\Re\lambda\) is small relative to \(|\Im\lambda|\), corresponding to oscillations that decay slowly. Whereas a classical memory requires many states to sustain such persistent oscillations, coherent quantum dynamics achieves them with a fixed environment dimension, yielding an arbitrarily large separation in memory complexity.

\begin{theorem}[Unbounded quantum--classical separation]
    A single-qubit memory suffices to generate RB sequences \(\vec f\) with exactly three visible decay modes and arbitrarily large classical memory complexity \(D_\RB(\vec f)\).
    \label{thm:separation}
\end{theorem}

\begin{proof}
    Consider a detuned Ising model with \(U_\tau=e^{-i\tau H}\), \(\tau>0\), and Hamiltonian
    \begin{equation}
        H
        =
        \frac{1}{2}
        \left[
            \frac{\pi}{2}I_S \otimes X_E + Z_S \otimes
            \left(
                Z_E + \frac{1}{2}I_E
            \right)
        \right].
        \label{eq:detuned-ising}
    \end{equation}
    Prepare both \(S\) and \(E\) in \(\ket{0}\) and perform an ideal measurement on \(S\), giving \(F_m(\tau) = [1 + f_m(\tau)] / 2\).
    The RB transfer map \(\mathcal{E}_\RB\) preserves \(\mathcal{V} \coloneq \operatorname{span} \{I_E, Y_E, Z_E\}\)~[\cref{subsec:app-ising-transfer}], i.e., \(\mathcal{E}_\RB(\mathcal{V}) \subseteq \mathcal{V}\). Let \(\mathbf{M}_\tau \in \mathbb{R}^{3\times 3}\) represent its action on the ordered operator basis \((I_E, Y_E, Z_E)\). Since \(\rho_E=(I_E+Z_E)/2\), and only \(I_E\) has nonzero trace,
    \begin{equation}
        f_m(\tau) = (1, 0, 0) \mathbf{M}^m_\tau(1, 0, 1)^\top.
    \end{equation}
    For sufficiently small \(\tau > 0\), \(\mathbf{M}_\tau\) has three distinct eigenvalues consisting of one real eigenvalue \(\lambda_0\) and a conjugate pair \(\lambda_\pm\). Thus
    \begin{equation}
        f_m(\tau) = p_0\lambda_0^m + p_+\lambda_+^m + p_-\lambda_-^m,
    \end{equation}
    with eigenvalues and weights~[\cref{subsec:app-ising-transfer}]
    \begin{equation}
        \begin{aligned}
            \lambda_\pm &= 1 \pm \frac{i \pi \tau}{2} - \left(\frac{\pi^2}{8} + \frac{1}{3}\right)\tau^2 + O(\tau^3),
            \\
            \lambda_0 &= 1 - \frac{5}{12}\tau^2 + O(\tau^3),
            \\
            p_\pm &= \pm \frac{i\tau}{3\pi} + O(\tau^2),
            \qquad
            p_0 = 1 + O(\tau^2).
            \label{eq:ising-spectrum}
        \end{aligned}
    \end{equation}
    For sufficiently small \(\tau > 0\), \(\DD(\lambda_+) \ge 6\) and all three weights are nonzero, so exactly three modes are visible. Applying \cref{eq:classical-certificate} to \(\lambda_+\) gives
    \begin{equation}
        D_\RB[\vec f(\tau)] \ge \DD(\lambda_+) = \frac{12\pi^2}{3\pi^2 + 8}\frac{1}{\tau} + O(1).
    \end{equation}
    The bound diverges as \(\tau\to0^+\), while the quantum memory remains a single qubit.
\end{proof}

For example, at \(\tau = 0.1\), \cref{eq:classical-certificate} already certifies a classical memory complexity of at least \(32\) states~[\cref{fig:nm-rb-regions}(b)]. Physically, the separation requires both coherent precession of \(E\) and state-dependent fault rates, driven by the \(I_S \otimes X_E\) and \(Z_S \otimes (Z_E + \tfrac{1}{2}I_E)\) terms, respectively. Removing the detuning gives \(\mathcal{E}_1^\dagger[\id_E] \propto \id_E\), collapsing the decay to a single exponential via \cref{prop:rb-blindness}, whereas complete post-interaction \(Z\)-dephasing on \(E\) reduces \(E\) to a two-state classical memory whose decay remains non-exponential but loses the oscillations~[\cref{fig:nm-rb-regions}(c)].

\section{Experimental accessibility}

Although \cref{thm:separation} establishes a divergence in classical memory complexity for exact ASF curves, an asymptotic separation need not be experimentally resolvable under finite sampling and other realistic constraints. In the detuned Ising construction~[\cref{eq:ising-spectrum}], decreasing \(\tau\) raises the classical memory lower bound while suppressing the oscillatory mode weights as \(p_\pm = O(\tau)\)~[\cref{fig:nm-rb-regions}(d)]. Because the real mode carries weight \(p_0 = 1 + O(\tau^2)\), \(f_m(\tau)\) approaches the single-exponential decay \(\lambda_0(\tau)^m\) uniformly across all sequence lengths,
\begin{equation}
    \sup_{m \ge 0} |f_m(\tau) - \lambda_0(\tau)^m| = O(\tau).
\end{equation}
At any fixed precision, a memoryless model therefore reproduces the decay even as the exact classical memory bound diverges.

More generally, certifying a large classical state count from a single pole requires oscillations with a sufficiently slow decay rate. Because \(\Theta_{N-1}\) contains the regular polygon with vertices at the \((N-1)\)th roots of unity, it covers the disk of radius \(\cos[\pi/(N - 1)]\)~[\cref{fig:nm-rb-regions}(a)]. By \cref{thm:region}, any visible decay mode \(\lambda\) certifying \(D_\RB(\vec f) \ge N\) (\(N \ge 6\), or \(N \ge 4\) for \(d \ge 3\)) must therefore satisfy \(|\lambda| > \cos[\pi/(N - 1)]\). The decay lifetime \(-1/\ln|\lambda|\) of such a mode is consequently lower bounded as
\begin{equation}
    -\frac{1}{\ln|\lambda|}
    > -\frac{1}{\ln\cos[\pi/(N\!-\!1)]}
    = \frac{2(N\!-\!1)^2}{\pi^2} + O(1).
    \label{eq:decay-lifetime-floor}
\end{equation}

To test how much of this separation survives realistic conditions, we simulate single-qubit RB coupled to a spectator spin under the unitary \(U = e^{-i\tau H}\) of Ref.~\cite{figueroa-romeroRandomizedBenchmarkingNonMarkovian2021}, with \(H = J X_S \otimes X_E + h_x(X_S + X_E) + h_y(Y_S + Y_E)\), \(J = 1.7\), \(h_x = 1.47\), \(h_y = -1.05\), and \(\tau = 0.029475\). Its exact transfer operator \(\mathcal{E}_\RB\) has two real modes (lifetimes \(86\) and \(470\) gates) and an oscillatory pair certifying \(D_\RB \ge 30\) via \cref{eq:classical-certificate}, with period \(\approx\! 59\) gates and lifetime \(\approx\! 174\) gates---above the \(170\)-gate floor of \cref{eq:decay-lifetime-floor}.

\begin{figure}[t]
    \centering
    \includegraphics[]{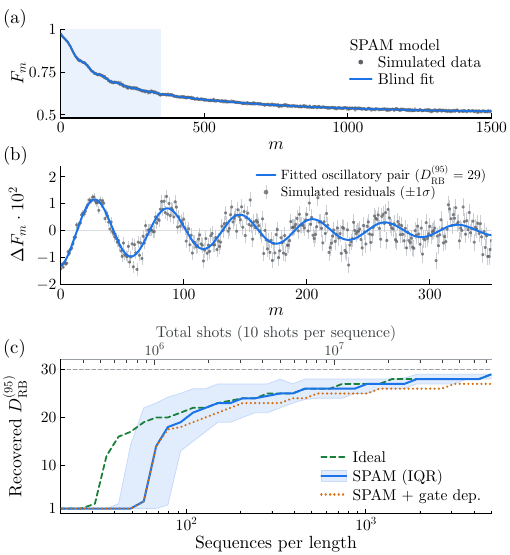}
    \caption{Simulated RB memory recovery for the single-spin spectator model of Ref.~\cite{figueroa-romeroRandomizedBenchmarkingNonMarkovian2021}. (a)~Simulated \(F_m\) compared against a blind multi-exponential fit from a separate experiment for the SPAM model at \(5000\) sequences per length (\(10\) shots per sequence); the shaded region marks the window \(m \le 350\) shown in (b). (b)~Oscillatory residual \(\Delta F_m \cdot 10^2\) obtained by subtracting the fitted offset \(B\) and the real modes from the simulated data, overlaid with the fitted oscillatory pair. (c)~Median recovered \(D_\RB^{(95)}\) across \(200\) independent experiments versus sequences per length for the three scenarios. The dashed horizontal line marks the analytic bound of \(30\).}
    \label{fig:pedro-model}
\end{figure}

We compare three scenarios across \(m = 0, 1, \dots, 1500\) with \(10\) shots per sequence: (i)~ideal preparation, inversion, and measurement; (ii)~\(1\%\) preparation, \(5\%\) environment excitation, and asymmetric \(1\%/3\%\) readout errors (SPAM) plus noisy inversion under \(U\); and (iii)~the same SPAM model with gate-dependent noise, compiling each Clifford into \(1\)--\(3\) native pulses~\cite{barendsSuperconductingQuantumCircuits2014,epsteinInvestigatingLimitsRandomized2014} and applying a rescaled joint step after each pulse to preserve the mean interaction time \(\tau\)~[\cref{subsec:app-sim-scenarios}].

Assuming neither the noise model nor the mode count, we fit each curve to up to \(10\) real and conjugate-pair exponentials by weighted least squares with modes initialized via ESPRIT~\cite{royESPRITestimationSignalParameters1989}. To avoid overfitting, we select the mode count minimizing the Bayesian information criterion \(\mathrm{BIC} = \chi^2 + k \ln N_m\), where \(\chi^2\) is the weighted sum of squared residuals and \(k\) is the number of fitted real parameters across the \(N_m\) sequence lengths. Instead of evaluating \cref{eq:classical-certificate} directly on the fitted poles, we test each \(D\)-state classical bound within the selected model by refitting with all oscillatory poles constrained to satisfy \cref{eq:dd-inequality} (and the corresponding bounds for \(D < 5\)) and computing \(\Delta\chi^2_D \coloneq \chi^2_D - \chi^2_{\min}\) relative to the unconstrained fit. We report \(D_\RB^{(95)}\) as the smallest \(D\) consistent with the unconstrained fit at the nominal one-sided \(95\%\) confidence level (\(\Delta\chi^2_D \le 2.71\); \cref{subsec:app-inference-workflow}).

\Cref{fig:pedro-model}(a)--(b) illustrates this procedure for the SPAM scenario at \(5000\) sequences per length, comparing the blind fit from one simulated experiment against data from a second, independent experiment. Although the oscillation has an amplitude of only \(1.4\%\) and the raw ASF \(F_m\) in (a) appears nearly smooth, the fit recovers \(D_\RB^{(95)} = 29\). Subtracting the fitted offset and real modes from the second experiment isolates the damped oscillation \(\Delta F_m\) in (b). \Cref{fig:pedro-model}(c) tracks the median \(D_\RB^{(95)}\) across \(200\) experiments versus sequences per length, with the top axis counting total shots across all \(1501\) lengths. The oscillation becomes resolvable around \(40\)--\(70\) sequences per length in the ideal scenario, and \(70\)--\(100\) with SPAM and noisy inversion. By \(206\) sequences per length (\(\approx \! 3.1 \times 10^5\) distinct circuits, \(\approx \! 3.1 \times 10^6\) total shots), the SPAM median reaches \(24\) with interquartile range (IQR) \(20\)--\(27\), and \(95\%\) of independent runs already certify \(D_\RB^{(95)} \ge 15\)--\(17\) across all three scenarios~[\cref{subsec:app-sim-results}]. By \(5000\) sequences, both ideal and SPAM medians reach \(29\) (\(5\)th percentiles \(27\)--\(28\)), approaching the exact bound of \(30\). Under the gate-dependent model, the recovered bound tracks just below the SPAM curve and reaches a median of \(27\) (\(5\)th percentile \(25\)) at \(5000\), closely approaching its shifted exact reference pole bound of \(28\)~[\cref{subsec:app-sim-scenarios}] and indicating that the oscillation remains recoverable under this native-pulse compilation model. Increasing shots per sequence barely improves the recovered bound, as sequence-to-sequence variance dominates over shot noise~\cite{granadeAcceleratedRandomizedBenchmarking2015}.

\begin{figure}[t]
    \centering
    \includegraphics[]{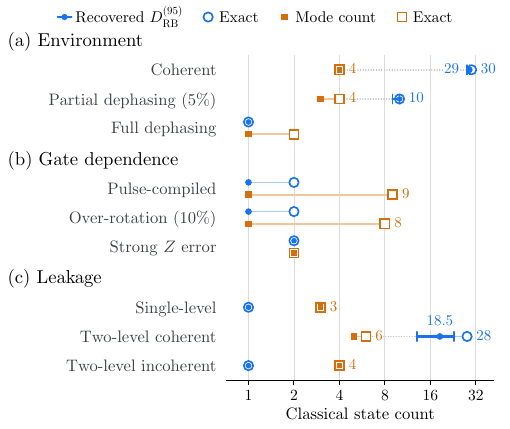}
    \caption{Recovered classical state bounds \(D_\RB^{(95)}\) and BIC-selected mode counts across noise mechanisms under ideal preparation, inversion, and readout; \(20{,}000\) single-shot sequences per length (\(m = 1,\dots,1500\)). Error bars represent IQR across \(200\) experiments. (a)~Single-spin spectator model of \cref{fig:pedro-model} under variable environmental dephasing. (b)~Memoryless gate-dependent errors: pulse-compiled local Hamiltonian, \(10\%\) pulse-level over-rotation, and a \(Z\) error on non-Pauli Cliffords with \(1\%\) depolarization. (c)~Leakage out of the computational subspace into one level or two coherently or incoherently coupled levels.}
    \label{fig:comparison}
\end{figure}

To distinguish coherent environmental memory from competing physical noise mechanisms, we apply the same blind-fit workflow~[cf.~\cref{fig:pedro-model}] across environmental-memory, memoryless gate-dependent, and leakage models~[\cref{fig:comparison}; model details in~\cref{subsec:app-comparison-models}]. For the spectator model of \cref{fig:pedro-model}, the excess of \(D_\RB^{(95)}\) over its four visible modes shrinks under \(5\%\) post-interaction \(Z\)-dephasing and vanishes under complete dephasing~[\cref{fig:comparison}(a)]. By contrast, none of the memoryless gate-dependent models tested produce a pole-derived bound exceeding their visible mode count~[\cref{fig:comparison}(b)]: weak pulse-level errors only add rapidly decaying transients~\cite{wallmanRandomizedBenchmarkingGatedependent2018,merkelRandomizedBenchmarkingConvolution2021,helsenGeneralFrameworkRandomized2022} far below the lifetime floor of \cref{eq:decay-lifetime-floor}, while even a strong \(Z\) error on non-Pauli Clifford gates engineered to oscillate admits an explicit two-state classical RB realization matching its two-mode count. Thus imperfect control can reproduce damped oscillations qualitatively, yet none of these memoryless models generate the excess classical memory bound produced by the coherent environment.

Leakage out of the computational subspace reveals a direct structural parallel to environmental memory~[\cref{fig:comparison}(c)]. Coupling \(\ket{1}\) to a single leakage level \(\ket{2}\) reduces under system twirling to classical population exchange, yielding only real decays. Coupling into two coherently interacting leakage levels \(\{\ket{2},\ket{3}\}\), however, preserves internal coherence untouched by the twirl and acts as an effective coherent memory, producing a substantial separation against nonnegative stochastic models unless the leakage subspace is dephased. A large excess of \(D_\RB^{(95)}\) over the mode count thus separates coherent environmental memory and coherent multi-level leakage from gate-dependent control errors, constraining plausible noise origins when paired with standard leakage checks.

Taken together, the numerical analyses suggest practical guidelines for probing environmental memory with RB. Single-length spacing avoids frequency aliasing---sampling every \(s\) gates probes only \(\lambda^s\), leaving frequencies ambiguous modulo \(2\pi/s\)---while deep circuits (\(m \gtrsim 1000\)) help to precisely characterize the slow real decays. Total shot count can be reduced substantially by keeping single-length spacing only over the initial oscillatory window while coarsening the tail, and by using single-shot sampling (\(K = 1\)), which minimizes estimator variance at fixed total shots. Randomizing the acquisition order of sequence lengths likewise helps prevent slow calibration drift from mimicking length-dependent dynamics. Finally, because the \(\Delta\chi^2_D\) test fixes the BIC-selected mode count and assumes gate-independent, time-independent classical realizations, underfitting weak modes can occasionally push \(D_\RB^{(95)}\) above the reference pole bound (e.g., in \(11\%\) of SPAM runs at \(93\) sequences per length, falling to \(2\%\) at \(5000\), and in \(21.5\%\) of the \(5\%\)-dephased runs where BIC drops a weak fourth mode; see \cref{subsec:app-sim-results,subsec:app-comparison-models}); it therefore serves as a practical finite-sample bound rather than a worst-case exclusion over arbitrary classical models.

\section{Discussion}
Operationally, our results position standard RB as a lightweight diagnostic between single-parameter fitting and full non-Markovian tomography. Without modifying the benchmarking circuit or assuming a microscopic prior, resolving an oscillation that persists over many periods rules out small classical-memory explanations of the noise. Across the memoryless gate-dependent models considered here, imperfect control does not generate this excess classical bound, suggesting that a large separation points to coherent memory beyond the computational subspace---whether from an external environment or coherent multi-level leakage. A stray periodic classical drive can likewise sustain oscillations because tracking its phase requires many classical states, though varying inter-gate delays separates such external drives from gate-coupled coherent memory.

Rigorously extending our spectral bounds to general gate-dependent noise and strengthening exact memory-complexity bounds into worst-case finite-sample exclusions over approximate classical realizations remain open. Moreover, since classicalization relies only on effective twirling by random gates, we expect analogous results for other randomization-based protocols, including interleaved~\cite{magesanEfficientMeasurementQuantum2012} and character~\cite{helsenNewClassEfficient2019} RB, cycle benchmarking~\cite{erhardCharacterizingLargescaleQuantum2019}, Pauli noise learning~\cite{harperEfficientLearningQuantum2020}, and logical RB~\cite{combesLogicalRandomizedBenchmarking2017}. More broadly, viewing such protocols as spectral inference on an environmental transfer operator bridges non-Markovian characterization with realization theory~\cite{andersonNonnegativeRealizationLinear1996,benvenutiTutorialPositiveRealization2004,wolfAssessingQuantumDimensionality2009,monrasQuantumLearningClassical2016} and quantum stochastic modeling~\cite{guQuantumMechanicsCan2012,binderPracticalUnitarySimulator2018,elliottExtremeDimensionalityReduction2020}.

\section*{Acknowledgments}
This research was supported by the Commonwealth through an Australian Government Research Training Program Scholarship [DOI: \url{https://doi.org/10.82133/C42F-K220}]. J.F.K. acknowledges support from the Agency for Science, Technology and Research (A*STAR) Research Attachment Programme (ARAP) at the Quantum Innovation Centre (Q.InC). A.R. and K.M. acknowledge the support from Advanced Quantum Algorithms and Solutions (AQAS) Grant No. S25Q9DA001/02 and the Centre for Quantum Technologies grant CQT\_SUTD\_2025\_01. V.S. is supported by the Australian Quantum Software Network (AQSN) and the Hon-Hai Research Institute. K.M. is supported by the Singapore Ministry of Education grant MOE Kick-Starter grant SKI\_2021\_07\_02. This research is supported by A*STAR under RIE2025 Japan--Singapore Joint Call for Proposals on Quantum 2025: Grant No./Project ID R25J4IR108. AI tools were used to assist with simulation and analysis code, symbolic verification, and manuscript drafting and editing. The authors take full responsibility for the content of this work.

\section*{Data availability}
The code and data supporting the findings of this study are available upon reasonable request and will be made publicly available upon publication.

\onecolumngrid
\appendix
\crefalias{section}{appendix}
\crefalias{subsection}{appendix}
\numberwithin{lemma}{section}
\renewcommand{\thelemma}{\thesection\arabic{lemma}}
\section{Clifford averaging and memory classicalization}
\label{sec:app-classicalization}

In this appendix, we show that averaging over gate-independent Clifford RB sequences with ideal inversion induces independent Clifford twirls on the system input--output pairs of the bulk process tensor. We then prove \cref{thm:memory-classicalization} and \cref{cor:quantum-memory-no-go} and derive the environmental branch-map decomposition of the twirled joint dynamics.

\subsection{Multitime Clifford twirling in RB}
\label{subsec:app-cumulative-frame}

Consider an RB sequence of length \(m\) on an \(n\)-qubit system \(S\) (dimension \(d = 2^n\)) interacting with an environment \(E\). Draw gates \(C_1,\ldots,C_m\) independently and uniformly from the Clifford group \(\mathsf{C}_n\) modulo global phases, and apply them to \(S\) in order. After each gate \(C_j\), a gate-independent joint CPTP map \(\Lambda_j\) acts on \(SE\). The sequence terminates with the ideal inverse of \(C_m \cdots C_1\) on \(S\).

Let \(G_j = C_j \cdots C_1\) denote the cumulative ideal gate after step \(j\), with \(G_0 = \id_S\). Since \(C_j = G_j G_{j-1}^\dagger\), the tuples \((C_1,\ldots,C_m)\) and \((G_1,\ldots,G_m)\) are in bijection, so for any \(g_1,\ldots,g_m \in \mathsf{C}_n\),
\begin{equation}
    \Pr(G_1 = g_1,\ldots,G_m = g_m) = |\mathsf{C}_n|^{-m}.
    \label{eq:app-independent-cumulative}
\end{equation}
The cumulative gates \(G_j\) are therefore independent and uniform. Writing \(\mathcal{G}_j[\cdot] \coloneq G_j(\cdot)G_j^\dagger\) and defining the cumulative-frame maps
\begin{equation}
    \widetilde{\Lambda}_{j,G_j}
    \coloneq
    (\mathcal{G}_j^\dagger \otimes \operatorname{id}_E)
    \circ \Lambda_j \circ
    (\mathcal{G}_j \otimes \operatorname{id}_E),
    \label{eq:app-toggling-map}
\end{equation}
substituting \(C_j = G_j G_{j-1}^\dagger\) and inserting the final ideal inverse \(\mathcal{G}_m^\dagger\) yields the overall joint channel
\begin{equation}
    \mathcal{R}_{\vec{C}}^{(m)}
    =
    \widetilde{\Lambda}_{m,G_m} \circ \cdots \circ \widetilde{\Lambda}_{1,G_1}.
    \label{eq:app-toggling-product}
\end{equation}
Because \(\Lambda_j\) is gate-independent, the only random variable in \(\widetilde{\Lambda}_{j,G_j}\) is \(G_j\). Independence of the \(G_j\) and multilinearity of composition therefore give
\begin{equation}
    \mathbb{E}_{\vec{C}}\!\left[\mathcal{R}_{\vec{C}}^{(m)}\right]
    =
    \overline{\Lambda}_m \circ \cdots \circ \overline{\Lambda}_1,
    \qquad
    \overline{\Lambda}_j
    \coloneq
    \mathbb{E}_G\!\left[\widetilde{\Lambda}_{j,G}\right].
    \label{eq:app-independent-joint-twirls}
\end{equation}
The environment \(E\) is carried between steps throughout this average, so temporal correlations through \(E\) can persist.

Let \(\ket{\Phi_d} \coloneq d^{-1/2}\sum_{a=0}^{d-1}\ket{aa}\) and \(\Phi \coloneq \ketbra{\Phi_d}{\Phi_d}\). The normalized Choi operator of a system channel \(\mathcal{A}\) is \(J(\mathcal{A}) \coloneq (\operatorname{id} \otimes \mathcal{A})[\Phi]\). Under \(\mathcal{A} \mapsto \mathcal{G}^\dagger \circ \mathcal{A} \circ \mathcal{G}\), the identity \((\id \otimes G)\ket{\Phi_d} = (G^\top \otimes \id)\ket{\Phi_d}\) transfers the input conjugation to the reference system, so \(J(\mathcal{A})\) is conjugated by \(G^\top \otimes G^\dagger\). Since inversion preserves the uniform Clifford distribution, averaging over \(G\) recovers the single-pair Choi twirl \(\TC[X]\) in \cref{eq:choi-twirl}.
To construct the normalized process-tensor Choi operator \(\widetilde{\Upsilon}_m\), initialize \(E\) in the fixed state \(\rho_E\); at each step \(j = 1,\ldots,m\), feed the system half of a fresh Bell pair \(\Phi\) into \(\Lambda_j\) while carrying \(E\) forward, retain each input--output pair \((\mathcal{H}_{\mathrm{S}_{\mathrm{in}}}^{(j)}, \mathcal{H}_{\mathrm{S}_{\mathrm{out}}}^{(j)})\), and trace out \(E\) at the end. Replacing \(\Lambda_j\) by \(\widetilde{\Lambda}_{j,G_j}\) conjugates only the \(j\)th retained pair by \(G_j^\top \otimes G_j^\dagger\), because subsequent maps act on fresh system inputs and the carried environment. Averaging over the independent \(G_j\) therefore produces \(\TC^{(m)}[\widetilde{\Upsilon}_m]\), where \(\TC^{(m)} = \TC^{\otimes m}\).

\subsection{Proofs of Theorem~1 and Corollary~1}
\label{subsec:app-classicalization-proof}

To compare different sequence lengths, we fix a sequence of joint maps \(\{\Lambda_j\}_{j \ge 1}\) and initial environment state \(\rho_E\), using the first \(m\) maps at length \(m\). On each system input--output pair, recall the orthogonal projectors \(\mathcal{B}_0 = \Phi\), \(\mathcal{B}_1 = \id - \Phi\), and normalized Choi states \(\widehat{\mathcal{B}}_x = \mathcal{B}_x / \Tr\mathcal{B}_x\).

\begin{proof}[Proof of \cref{thm:memory-classicalization}]
    Because the Clifford group is a unitary \(2\)-design~\cite{dankertExactApproximateUnitary2009}, the twirl in \cref{eq:choi-twirl} coincides with the Haar twirl. Under the representation \(C^* \otimes C\), \(\ket{\Phi_d}\) spans a one-dimensional invariant subspace and its orthogonal complement is irreducible. By Schur's lemma, \(\TC[X]\) is a linear combination of \(\mathcal{B}_0\) and \(\mathcal{B}_1\). Since the twirl preserves the expectation values of both projectors,
    \begin{equation}
        \TC[X]
        =
        \sum_{x=0}^1 \Tr(\mathcal{B}_x X)\,\widehat{\mathcal{B}}_x,
        \label{eq:app-single-pair-twirl}
    \end{equation}
    with \(\Tr\mathcal{B}_0 = 1\) and \(\Tr\mathcal{B}_1 = d^2 - 1\). Here \(\widehat{\mathcal{B}}_0\) and \(\widehat{\mathcal{B}}_1\) are the normalized Choi states of the extremal depolarizing channels \(\mathcal{D}_0[X] = X\) and \(\mathcal{D}_1[X] = [d\Tr(X)\id_S - X]/(d^2 - 1)\); for \(n\) qubits, \(\mathcal{D}_1\) is equivalently the uniform mixture of all nonidentity Pauli conjugations, making complete positivity explicit.

    By construction, \(\widetilde{\Upsilon}_m\) is positive semidefinite with unit trace. Because \(\Lambda_m\) is trace-preserving, applying it and discarding its system and environment outputs yields the same marginal as discarding its inputs; the \(m\)th reference subsystem then has reduced state \(\id/d\) independent of earlier pairs, which themselves realize \(\widetilde{\Upsilon}_{m-1}\) because the earlier maps are fixed across stopping lengths. Thus
    \begin{equation}
        \Tr_{\mathrm{S}_{\mathrm{out}}^{(m)}}\!\left(\widetilde{\Upsilon}_m\right)
        =
        \widetilde{\Upsilon}_{m-1} \otimes \frac{\id_{\mathrm{S}_{\mathrm{in}}^{(m)}}}{d},
        \qquad
        \widetilde{\Upsilon}_0 = 1,
        \label{eq:app-normalized-causality}
    \end{equation}
    with tensor factors ordered by increasing step.

    Applying \cref{eq:app-single-pair-twirl} independently to each pair establishes \cref{eq:memory-classicalization}. Each weight \(\gamma_{\vec{x}}\) is nonnegative as the expectation value of a positive projector in a positive operator, and \(\mathcal{B}_0 + \mathcal{B}_1 = \id\) with \(\Tr\widetilde{\Upsilon}_m = 1\) implies \(\sum_{\vec{x}}\gamma_{\vec{x}} = 1\). Summing \(\gamma_{x_1,\ldots,x_m}\) over \(x_m\) inserts \(\mathcal{B}_0 + \mathcal{B}_1 = \id\) on the final pair; tracing out that pair via \cref{eq:app-normalized-causality} (and using \(\Tr[\id/d] = 1\)) leaves \(\widetilde{\Upsilon}_{m-1}\), yielding
    \begin{equation}
        \sum_{x_m=0}^1 \gamma_{x_1,\ldots,x_m}
        =
        \Tr\!\left[
            \left(\bigotimes_{j=1}^{m-1} \mathcal{B}_{x_j}^{(j)}\right)
            \widetilde{\Upsilon}_{m-1}
        \right]
        = \gamma_{x_1,\ldots,x_{m-1}}.
        \label{eq:app-history-consistency}
    \end{equation}
    Hence the weights \(\gamma_{\vec{x}}\) form a consistent classical stochastic process across sequence lengths.
\end{proof}

\begin{proof}[Proof of \cref{cor:quantum-memory-no-go}]
    We construct an explicit process-separable realization on the countable history state space \(\bigcup_{j \ge 0}\{0,1\}^j\). Initialize the classical latent state to the empty history \(\varnothing\), with \(\gamma_\varnothing = 1\). Given current history \(h = (x_1,\ldots,x_j)\), write \(hx\) for the history obtained by appending \(x \in \{0,1\}\), draw the next label with probability
    \begin{equation}
        \Pr(x \mid h)
        =
        \begin{cases}
            \gamma_{hx}/\gamma_h, & \gamma_h > 0,\\
            1/2, & \gamma_h = 0,
        \end{cases}
        \label{eq:app-history-model}
    \end{equation}
    apply \(\mathcal{D}_x\) to \(S\), and update the latent state from \(h\) to \(hx\). Normalization follows from \cref{eq:app-history-consistency}, zero-probability histories are never reached, and multiplying conditional probabilities along a path recovers \(\gamma_{x_1,\ldots,x_m}\).

    Because this update rule is independent of the stopping length and every conditional system operation \(\mathcal{D}_x\) is CPTP, it defines a valid process-separable (classical common-cause) process whose normalized Choi operator equals \cref{eq:memory-classicalization} for every \(m\). Moreover, each \(\mathcal{D}_x\) commutes with Clifford conjugation, so the counterpart is invariant under \(\TC^{(m)}\). Since the ASF is obtained by contracting the twirled process tensor with the initial system state \(\rho_S\), identity channels between steps, and final system effect \(M\), the original process and its classical counterpart yield identical ASFs for all \(m\), \(\rho_S\), and \(M\).

    To evaluate this ASF explicitly, decompose \(\rho_S = \id_S/d + \Delta_S\) with \(\Tr\Delta_S = 0\). Both extremal channels are unital and satisfy \(\mathcal{D}_x[\Delta_S] = \eta_x \Delta_S\), with \(\eta_0 = 1\) and \(\eta_1 = -(d^2-1)^{-1}\). Along any fixed history \(\vec{x}\),
    \begin{equation}
        (\mathcal{D}_{x_m} \circ \cdots \circ \mathcal{D}_{x_1})[\rho_S]
        =
        \frac{\id_S}{d} + \left(\prod_{j=1}^m \eta_{x_j}\right)\Delta_S.
        \label{eq:app-history-output}
    \end{equation}
    Averaging over \(\gamma_{\vec{x}}\) and contracting with \(M\) recovers \cref{eq:asf,eq:expectation-product}, with \(B = \Tr(M)/d\), \(A = \Tr(M\Delta_S)\), and \(f_0 = 1\).
\end{proof}

\subsection{Environmental branch maps}
\label{subsec:app-branch-maps}

The history weights \(\gamma_{\vec{x}}\) can also be expressed directly in terms of the joint maps \(\Lambda_j\) and \(\rho_E\). Let \(\{P_\mu\}_{\mu=0}^{d^2-1}\) be the Hermitian, phase-free \(n\)-qubit Pauli basis with \(P_0 = \id_S\) and \(\Tr(P_\mu P_\nu) = d\delta_{\mu\nu}\). Given a Kraus decomposition \(\Lambda_j[Q] = \sum_\alpha K_\alpha^{(j)} Q K_\alpha^{(j)\dagger}\), expand each Kraus operator as
\begin{equation}
    K_\alpha^{(j)}
    =
    \sum_{\mu=0}^{d^2-1} P_\mu \otimes A_{\alpha\mu}^{(j)},
    \qquad
    A_{\alpha\mu}^{(j)}
    \coloneq
    \frac{1}{d}\Tr_S\!\left[(P_\mu \otimes \id_E) K_\alpha^{(j)}\right].
    \label{eq:app-kraus-pauli-expansion}
\end{equation}
Averaging over the Pauli subgroup eliminates cross terms \(\mu \ne \nu\), and transitivity of the Clifford group on nonidentity Paulis (up to phases) maps every \(\mu \ge 1\) term onto \(\mathcal{D}_1\), while \(\mu = 0\) yields \(\mathcal{D}_0\). Defining the completely positive environmental branch maps
\begin{equation}
    \mathcal{E}_0^{(j)}[R]
    \coloneq
    \sum_\alpha A_{\alpha 0}^{(j)} R A_{\alpha 0}^{(j)\dagger},
    \qquad
    \mathcal{E}_1^{(j)}[R]
    \coloneq
    \sum_\alpha \sum_{\mu=1}^{d^2-1} A_{\alpha\mu}^{(j)} R A_{\alpha\mu}^{(j)\dagger},
    \label{eq:app-environment-branches}
\end{equation}
linearity on product operators yields the channel decomposition
\begin{equation}
    \overline{\Lambda}_j
    =
    \mathcal{D}_0 \otimes \mathcal{E}_0^{(j)}
    +
    \mathcal{D}_1 \otimes \mathcal{E}_1^{(j)},
    \label{eq:app-joint-instrument-decomposition}
\end{equation}
which uniquely determines \(\mathcal{E}_0^{(j)}\) and \(\mathcal{E}_1^{(j)}\) by the linear independence of \(\mathcal{D}_0\) and \(\mathcal{D}_1\). Trace preservation of \(\Lambda_j\) and Pauli orthogonality give
\begin{equation}
    \sum_{\alpha,\mu} A_{\alpha\mu}^{(j)\dagger} A_{\alpha\mu}^{(j)}
    =
    \frac{1}{d}\Tr_S\!\left[\sum_\alpha K_\alpha^{(j)\dagger} K_\alpha^{(j)}\right]
    = \id_E,
    \label{eq:app-instrument-normalization}
\end{equation}
so \(\mathcal{E}_\env^{(j)} \coloneq \mathcal{E}_0^{(j)} + \mathcal{E}_1^{(j)}\) is CPTP, while each \(\mathcal{E}_x^{(j)}\) is CP and trace-nonincreasing (forming a quantum instrument on \(E\)). Composing the branch maps along history \(\vec{x}\) yields the unnormalized conditional environment state \(\sigma_{\vec{x}} = \mathcal{E}_{x_m}^{(m)} \circ \cdots \circ \mathcal{E}_{x_1}^{(1)}[\rho_E]\). Because the Choi products \(\bigotimes_{j=1}^m \widehat{\mathcal{B}}_{x_j}^{(j)}\) for distinct histories have orthogonal supports, tracing out \(E\) recovers the weights in \cref{eq:memory-classicalization},
\begin{equation}
    \gamma_{\vec{x}}
    =
    \Tr(\sigma_{\vec{x}})
    =
    \Tr\!\left(\mathcal{E}_{x_m}^{(m)} \circ \cdots \circ \mathcal{E}_{x_1}^{(1)}[\rho_E]\right),
    \label{eq:app-instrument-history-weights}
\end{equation}
which specializes to \cref{eq:weights-composition} for time-independent joint dynamics \(\Lambda_j = \Lambda\).

\section{Visible poles and correlated boundaries}
\label{sec:app-transfer-operators}

For repeated joint dynamics \(\Lambda_j = \Lambda\) and a finite environment of dimension \(d_E\), substituting the branch-map weights of \cref{eq:app-instrument-history-weights} into \cref{eq:expectation-product} recovers \cref{eq:rb-transfer-map,eq:rb-transfer-powers} (and, for step-dependent dynamics, an ordered product \(\mathcal{E}_\RB^{(m)} \circ \cdots \circ \mathcal{E}_\RB^{(1)}\) of \(\mathcal{E}_\RB^{(j)} \coloneq \sum_x \eta_x \mathcal{E}_x^{(j)}\)). Because \(\mathcal{E}_0\) and \(\mathcal{E}_1\) are CP, \(\mathcal{E}_\RB\) preserves Hermiticity, though its signed weighting can alter the trace and need not preserve positivity.

Before analyzing individual modes and general boundaries, note the process-level consequence of \cref{prop:rb-blindness}: when \(\mathcal{E}_1^\dagger[\id_E] = c\id_E\) with \(c \in [0,1]\), trace preservation of \(\mathcal{E}_0 + \mathcal{E}_1\) implies \(\mathcal{E}_0^\dagger[\id_E] = (1 - c)\id_E\). Writing \(c_0 \coloneq 1 - c\) and \(c_1 \coloneq c\), every unnormalized environment state \(R\) obeys \(\Tr(\mathcal{E}_x[R]) = c_x \Tr(R)\), so \cref{eq:weights-composition} factorizes as
\begin{equation}
    \gamma_{x_1,\ldots,x_m} = \prod_{j=1}^m c_{x_j}.
    \label{eq:app-iid-branch-weights}
\end{equation}
By \cref{eq:memory-classicalization}, the twirled bulk process is then \(\bigotimes_{j=1}^m [(1 - c)\widehat{\mathcal{B}}_0^{(j)} + c\widehat{\mathcal{B}}_1^{(j)}]\), an i.i.d.\ sequence of Markovian depolarizing channels even when the joint \(SE\) dynamics retains memory. For a fixed \(\rho_E\), a single exponential can also occur if all other mode weights vanish, which we formalize next.

\subsection{Visible poles and minimum linear realization}
\label{subsec:app-visible-poles}

Choose a Hilbert--Schmidt orthonormal Hermitian operator basis \(\{Q_\mu\}_{\mu=0}^{d_E^2-1}\) on \(E\). In this basis, the Liouville representation \(f_m = \dbraket{\id_E | \mathbf{E}_\RB^m | \rho_E}\) takes the real matrix form \(f_m = u^\top \mathbf{E}_\RB^m v\), where
\begin{equation}
    (\mathbf{E}_\RB)_{\mu\nu} \coloneq \Tr\!\left(Q_\mu \mathcal{E}_\RB[Q_\nu]\right),
    \qquad
    v_\mu \coloneq \Tr(Q_\mu \rho_E),
    \qquad
    u_\mu \coloneq \Tr Q_\mu.
    \label{eq:app-liouville-definitions}
\end{equation}
When \(\mathbf{E}_\RB\) is diagonalizable with spectral projectors \(\Pi_\lambda\), this expands as \(f_m = \sum_\lambda p_\lambda \lambda^m\) with residues \(p_\lambda = u^\top \Pi_\lambda v = \dbraket{\id_E | \Pi_\lambda | \rho_E}\), which may be negative or complex. A visible conjugate pair \(\lambda = r e^{i\theta}\) and \(\lambda^*\) contributes \(2|p_\lambda| r^m \cos(m\theta + \arg p_\lambda)\).

For any nonzero traceless Hermitian system operator \(X\), \cref{eq:app-joint-instrument-decomposition} gives \(\overline{\Lambda}[X \otimes R] = X \otimes \mathcal{E}_\RB[R]\). Because the twirled CPTP channel \(\overline{\Lambda}\) is trace-norm contractive on Hermitian operators, its restriction to this invariant subspace is power bounded. Every eigenvalue \(\lambda \in \spec(\mathbf{E}_\RB)\) therefore satisfies \(|\lambda| \le 1\), with only size-one Jordan blocks on the unit circle.

More generally, for any scalar sequence \(s = (s_m)_{m \ge 0}\) admitting a finite-dimensional linear realization \(s_m = a^\top L^m b\), define its resolvent
\begin{equation}
    g_s(z)
    \coloneq
    \sum_{m=0}^\infty \frac{s_m}{z^{m+1}}
    =
    a^\top (z\id - L)^{-1} b
    \label{eq:app-scalar-resolvent}
\end{equation}
for sufficiently large \(|z|\). For the contrast sequence, \(g_f(z) = u^\top (z\id - \mathbf{E}_\RB)^{-1} v\) for \(|z| > 1\). The poles of \(g_s(z)\) written in lowest terms are the \emph{visible poles} of \(s\), denoted \(\spec_{\mathrm{vis}}(s)\), with \(\nu_\lambda\) the order of the pole at \(\lambda\).

\begin{lemma}[Visible poles and minimum linear realization]
    In every finite-dimensional realization \(s_m = a^\top L^m b\) of an exact sequence \(s = (s_m)_{m \ge 0}\), each visible pole \(\lambda \in \spec_{\mathrm{vis}}(s)\) is an eigenvalue of \(L\) with a Jordan block of size at least \(\nu_\lambda\). For the Hankel matrix \(\mathsf{H}_s = (s_{i+j})_{i,j \ge 0}\), the minimum linear realization dimension is
    \begin{equation}
        r_{\mathrm{lin}}(s)
        =
        \operatorname{rank}\mathsf{H}_s
        =
        \sum_{\lambda \in \spec_{\mathrm{vis}}(s)} \nu_\lambda.
        \label{eq:app-minimum-linear-order}
    \end{equation}
    \label{lem:visible-poles}
\end{lemma}

\begin{proof}
    Every realization of the exact sequence generates the same Laurent series \(g_s(z)\) near infinity and hence the same rational function. For a Jordan block \(J = \lambda\id + K\) of size \(k\), \((z\id - J)^{-1} = \sum_{j=0}^{k-1} K^j / (z - \lambda)^{j+1}\). Because contraction with \(a^\top\) and \(b\) can cancel terms but cannot raise pole orders, a visible pole of order \(\nu_\lambda\) requires a Jordan block at \(\lambda\) of size at least \(\nu_\lambda\) in every realization.

    Any \(N\)-dimensional realization factors the Hankel matrix as \((\mathsf{H}_s)_{ij} = (a^\top L^i)(L^j b)\), so \(\operatorname{rank}\mathsf{H}_s \le N\). Conversely, the column span of \(\mathsf{H}_s\) is invariant under the coordinate left shift \((x_0,x_1,\ldots) \mapsto (x_1,x_2,\ldots)\), which maps column \(h_j = (s_{i+j})_{i \ge 0}\) to \(h_{j+1}\); starting from \(h_0\) and reading out the first entry after \(m\) shifts recovers \(s_m\), giving a realization of dimension \(\operatorname{rank}\mathsf{H}_s\).

    Let \(q(z) = \sum_{k=0}^n q_k z^k\) (with \(q_n = 1\)) be the denominator of \(g_s(z)\) in lowest terms. The required Jordan blocks at distinct visible poles bound any realization dimension below by \(n = \sum_{\lambda \in \spec_{\mathrm{vis}}(s)} \nu_\lambda\). Because \(q(z) g_s(z)\) is a polynomial, the coefficient of \(z^{-(m+1)}\) vanishes for all \(m \ge 0\), yielding the recurrence
    \begin{equation}
        s_{m+n} + \sum_{k=0}^{n-1} q_k s_{m+k} = 0,
        \qquad
        m \ge 0.
        \label{eq:app-minimal-recurrence}
    \end{equation}
    This places \(h_n\), and by shifting every subsequent column, in the span of the first \(n\) columns. Thus \(\operatorname{rank}\mathsf{H}_s \le n\), establishing \cref{eq:app-minimum-linear-order}.
\end{proof}

A pole term \((z - \lambda)^{-(k+1)}\) produces the polynomially weighted mode \(\binom{m}{k}\lambda^{m-k}\) for \(\lambda \ne 0\) and \(m \ge k\), whereas \(z^{-(k+1)}\) contributes only a finite transient at \(m = k\). When all visible poles are simple, \(r_{\mathrm{lin}}(s)\) counts the distinct visible eigenvalues, including both members of each conjugate pair.

For product preparation and system-only readout, a quantum environment gives \(r_{\mathrm{lin}}(\vec{f}) \le d_E^2\) and the \(D\)-state classical model of \cref{sec:app-classical-spectrum} gives \(r_{\mathrm{lin}}(\vec{f}) \le D\), hence \(d_E \ge \lceil\sqrt{r_{\mathrm{lin}}(\vec{f})}\rceil\) and \(D \ge r_{\mathrm{lin}}(\vec{f})\). Because linear realizations ignore channel positivity and stochasticity, physical realizations can require strictly higher dimension. For the ASF \(F_m = B + A f_m\), we have \(g_F(z) = A g_f(z) + B/(z - 1)\); when \(A \ne 0\), the offset can add or cancel a pole at \(1\), and \((F_m - B)/A\) recovers the contrast.

\subsection{Correlated preparation and readout}
\label{subsec:app-correlated-boundaries}

We now allow an arbitrary joint initial state \(\rho_{SE}\) and joint measurement effect \(0 \le M_{SE} \le \id_{SE}\), both fixed independently of the sampled Clifford sequence and sequence length. Any fixed joint CPTP map \(\Lambda_{\mathrm{end}}\) applied after the ideal inverse is absorbed into \(M_{SE} = \Lambda_{\mathrm{end}}^\dagger[M \otimes \id_E]\), whereas an error depending on the sampled inverse gate can make the effective boundary sequence-dependent.

Define the complementary projectors onto the system identity and traceless sectors,
\begin{equation}
    \mathcal{P}_0[X] \coloneq \frac{\Tr X}{d}\,\id_S,
    \qquad
    \mathcal{P}_1[X] \coloneq X - \mathcal{P}_0[X].
    \label{eq:app-system-sector-projectors}
\end{equation}
Substituting \(\mathcal{D}_x = \mathcal{P}_0 + \eta_x \mathcal{P}_1\) into \cref{eq:app-joint-instrument-decomposition} yields \(\overline{\Lambda} = \mathcal{P}_0 \otimes \mathcal{E}_\env + \mathcal{P}_1 \otimes \mathcal{E}_\RB\), whose powers decouple across the two sectors:
\begin{equation}
    \overline{\Lambda}^{\circ m}
    =
    \mathcal{P}_0 \otimes \mathcal{E}_\env^{\circ m}
    +
    \mathcal{P}_1 \otimes \mathcal{E}_\RB^{\circ m}.
    \label{eq:app-bulk-sector-powers}
\end{equation}
Choose a Hilbert--Schmidt orthonormal Hermitian basis \(\{S_a\}_{a=0}^{d^2-1}\) on \(S\) with \(S_0 = \id_S/\sqrt{d}\), and expand
\begin{equation}
    \rho_{SE} = \sum_{a=0}^{d^2-1} S_a \otimes R_a,
    \qquad
    M_{SE} = \sum_{a=0}^{d^2-1} S_a \otimes M_a,
    \label{eq:app-boundary-expansions}
\end{equation}
where \(R_a = \Tr_S[(S_a \otimes \id_E)\rho_{SE}]\) and \(M_a = \Tr_S[(S_a \otimes \id_E)M_{SE}]\). Contracting \(\overline{\Lambda}^{\circ m}[\rho_{SE}]\) with \(M_{SE}\) yields the general ASF~\cite{figueroa-romeroRandomizedBenchmarkingNonMarkovian2021}
\begin{equation}
    F_m
    =
    \Tr\!\left(M_0 \mathcal{E}_\env^{\circ m}[R_0]\right)
    +
    \sum_{a=1}^{d^2-1} \Tr\!\left(M_a \mathcal{E}_\RB^{\circ m}[R_a]\right).
    \label{eq:app-general-boundary-asf}
\end{equation}
For system-only readout (\(M_{SE} = M \otimes \id_E\)), \(M_0 = (\Tr M)\id_E/\sqrt{d}\) and \(R_0 = \Tr_S(\rho_{SE})/\sqrt{d}\); trace preservation of \(\mathcal{E}_\env\) then reduces the first term to the constant \(B = \Tr(M)/d\) even when \(\rho_{SE}\) is correlated. If preparation is also a product state, \(R_a = \Tr(S_a \rho_S)\rho_E\) and the traceless sum recovers \(A f_m\). By contrast, joint readout (such as a joint terminal noise map) can make modes of \(\mathcal{E}_\env\) visible. For step-dependent bulk maps, each power \(\mathcal{E}_\beta^{\circ m}\) in \cref{eq:app-bulk-sector-powers,eq:app-general-boundary-asf} is replaced by the ordered product \(\mathcal{E}_\beta^{(m)} \circ \cdots \circ \mathcal{E}_\beta^{(1)}\) for \(\beta \in \{\env, \RB\}\).

\begin{lemma}[Fixed-boundary spectral and rank bounds]
    For any time-independent, gate-independent \(D\)-state classical RB model with fixed preparation and readout, the visible poles \(\spec_{\mathrm{vis}}(F)\) of the raw ASF and its minimum linear dimension satisfy
    \begin{equation}
        \spec_{\mathrm{vis}}(F)
        \subseteq
        \spec(\mathbf{T}_\env) \cup \spec(\mathbf{T}_\RB)
        \subseteq
        \Theta_D \cup \Omega_D,
        \qquad
        r_{\mathrm{lin}}(F) \le 2D.
        \label{eq:app-boundary-spectral-inclusion}
    \end{equation}
    \label{lem:correlated-boundaries}
\end{lemma}

\begin{proof}
    Classical preparation and readout are block diagonal in the memory state \(j \in \{1,\ldots,D\}\), with system blocks \(\rho_j \ge 0\) (\(\sum_j \Tr\rho_j = 1\)) and \(0 \le M_j \le \id_S\). In \cref{eq:app-boundary-expansions}, the boundary operators reduce to vectors with components \((r_a)_j = \Tr(S_a \rho_j)\) and \((\ell_a)_j = \Tr(S_a M_j)\), so \cref{eq:app-general-boundary-asf} becomes
    \begin{equation}
        F_m
        =
        \ell_0^\top \mathbf{T}_\env^m r_0
        +
        \sum_{a=1}^{d^2-1} \ell_a^\top \mathbf{T}_\RB^m r_a,
        \label{eq:app-classical-general-boundary-asf}
    \end{equation}
    where \(\mathbf{T}_\env = \mathbf{T}_0 + \mathbf{T}_1\) and \(\mathbf{T}_\RB = \mathbf{T}_0 - \mathbf{T}_1/(d^2-1)\) are the classical sector matrices derived in \cref{sec:app-classical-spectrum}. By \cref{eq:app-scalar-resolvent}, the two sector contributions to \(g_F(z)\) have denominators dividing \(\det(z\id - \mathbf{T}_\env)\) and \(\det(z\id - \mathbf{T}_\RB)\), respectively. Thus every visible pole lies in \(\spec(\mathbf{T}_\env) \cup \spec(\mathbf{T}_\RB)\), and the reduced denominator has degree at most \(2D\), giving \(r_{\mathrm{lin}}(F) \le 2D\) by \cref{lem:visible-poles}. Column-stochasticity of \(\mathbf{T}_\env\) places \(\spec(\mathbf{T}_\env) \subseteq \Theta_D\), while \(\spec(\mathbf{T}_\RB) \subseteq \Omega_D\) by definition.
\end{proof}

Combining \cref{lem:correlated-boundaries} with \cref{thm:region} and the small-state enclosures of \cref{subsec:app-memory-bounds} yields \(\spec_{\mathrm{vis}}(F) \subseteq \Theta_D\) for all \(D \ge 5\) (extending to \(D \ge 3\) for \(d \ge 3\)), and \(\spec_{\mathrm{vis}}(F) \subseteq \Theta_{D+1}\) for the remaining small-state cases. For system-only readout, the first term in \cref{eq:app-classical-general-boundary-asf} reduces to the constant \(B\), so \(F_m - B\) involves \(\mathbf{T}_\RB\) alone and satisfies \(r_{\mathrm{lin}}(F - B) \le D\).

\section{Classical transfer matrices and spectral region}
\label{sec:app-classical-spectrum}

In this appendix, we reduce arbitrary time-independent \(D\)-state classical memories to the signed transfer matrix \(\mathbf{T}_\RB\), prove \cref{thm:region} for both \(D \ge 5\) and \(D < 5\), establish visibility density and sharpness of the Dmitriev--Dynkin slope bound, and summarize the resulting classical memory bounds.

\subsection{Reduction to the classical RB model}
\label{subsec:app-classical-model}

In a \(D\)-state classical memory with repeated, gate-independent dynamics, let \(\rho_j\) denote the unnormalized system state conditioned on latent state \(j \in \{1,\ldots,D\}\). One joint step acts as \(\rho_i' = \sum_j \mathcal{A}_{ij}[\rho_j]\), where each \(\mathcal{A}_{ij}\) is CP and \(\sum_i \mathcal{A}_{ij}\) is trace-preserving for every \(j\). Applying the single-pair Clifford twirl of \cref{sec:app-classicalization} yields
\begin{equation}
    \overline{\mathcal{A}}_{ij}
    =
    (\mathbf{T}_0)_{ij}\mathcal{D}_0 + (\mathbf{T}_1)_{ij}\mathcal{D}_1,
    \qquad
    (\mathbf{T}_x)_{ij}
    =
    \Tr\!\left[\mathcal{B}_x J(\mathcal{A}_{ij})\right],
    \label{eq:app-classical-instrument-reduction}
\end{equation}
where \(J(\mathcal{A}_{ij}) = (\operatorname{id} \otimes \mathcal{A}_{ij})[\Phi]\). Complete positivity implies \(\mathbf{T}_x \ge 0\), and trace preservation of \(\sum_i \mathcal{A}_{ij}\) gives \(\mathbf{1}^\top(\mathbf{T}_0 + \mathbf{T}_1) = \mathbf{1}^\top\). Conversely, any nonnegative pair \((\mathbf{T}_0, \mathbf{T}_1)\) with column-stochastic sum defines a valid classical-memory step via \cref{eq:app-classical-instrument-reduction}. Setting \(q \coloneq (d^2 - 1)^{-1} = -\eta_1\), the classical RB transfer matrix and contrast for product preparation \(\rho_j = \pi_j \rho_S\) and system-only readout are
\begin{equation}
    \mathbf{T} \coloneq \mathbf{T}_\RB = \mathbf{T}_0 - q\mathbf{T}_1,
    \qquad
    f_m = \mathbf{1}^\top \mathbf{T}^m \bm{\pi},
    \label{eq:app-classical-rb-transfer}
\end{equation}
with \(\bm{\pi} \ge 0\) and \(\mathbf{1}^\top \bm{\pi} = 1\). Here \(D\) counts all latent registers, including any internal clock or history variable.

Because branch \(1\) carries the factor \(-q\), a negative entry of magnitude \(b\) in \(\mathbf{T}\) requires at least \(b/q\) in the corresponding entry of \(\mathbf{T}_1\), constraining the signed column sums of \(\mathbf{T}\).

\begin{lemma}[Admissible classical RB transfer matrices]
    A real \(D \times D\) matrix \(\mathbf{T}\) is a classical RB transfer matrix if and only if its entrywise positive and negative parts \(\mathbf{T}^+\) and \(\mathbf{T}^-\) satisfy
    \begin{equation}
        \sum_{i=1}^D \left(\mathbf{T}^+_{ij} + q^{-1}\mathbf{T}^-_{ij}\right) \le 1
        \qquad
        \text{for every column } j.
        \label{eq:app-signed-column-budget}
    \end{equation}
    \label{lem:admissible-classical-transfer}
\end{lemma}

\begin{proof}
    Necessity follows from \(\mathbf{T}^+ \le \mathbf{T}_0\) and \(\mathbf{T}^- \le q\mathbf{T}_1\). Conversely, let \(u_j \coloneq 1 - \sum_i (\mathbf{T}^+_{ij} + q^{-1}\mathbf{T}^-_{ij}) \ge 0\) be the unused budget in column \(j\), choose any nonnegative matrix \(R\) with column sums \(\sum_i R_{ij} = u_j / (1 + q)\), and set
    \begin{equation}
        \mathbf{T}_0 = \mathbf{T}^+ + qR,
        \qquad
        \mathbf{T}_1 = q^{-1}\mathbf{T}^- + R.
        \label{eq:app-budget-channel-construction}
    \end{equation}
    Then \(\mathbf{T}_0, \mathbf{T}_1 \ge 0\), \(\mathbf{T}_0 - q\mathbf{T}_1 = \mathbf{T}\), and \(\mathbf{1}^\top(\mathbf{T}_0 + \mathbf{T}_1) = \mathbf{1}^\top\).
\end{proof}

For \(0 < q \le 1/3\), denote this compact convex matrix set by \(\mathcal{M}_D(q)\) and its eigenvalue region by \(\Omega_D(q) \coloneq \bigcup_{\mathbf{T} \in \mathcal{M}_D(q)} \spec(\mathbf{T})\) (written \(\Omega_D\) in \cref{thm:region} at fixed \(q = (d^2-1)^{-1}\)). The column budget implies \(\|\mathbf{T}\|_1 \le 1\), confining \(\Omega_D(q)\) to the closed unit disk. The regions are compact, conjugation symmetric, and nested in \(D\) (by adjoining an unused state). Taking \(\mathbf{T}_1 = 0\) realizes every column-stochastic matrix, immediately giving \(\Theta_D \subseteq \Omega_D(q)\).

We use two elementary properties of the Karpelevi\v{c} regions \(\Theta_N\) (\(N \ge 2\)): \(\Theta_N\) contains \([-1,1]\) (from \(2 \times 2\) stochastic matrices) and is star-shaped about the origin (if \(Pv = \lambda v\) with \(\lambda \ne 1\) for a row-stochastic matrix \(P\) with stationary vector \(w^\top P = w^\top\), then \(w^\top v = 0\), so \([sP + (1 - s)\mathbf{1}w^\top]v = s\lambda v\) for \(0 \le s \le 1\)). Moreover, \(\Theta_N\) contains the regular \(N\)-gon \(\operatorname{conv}\{e^{2\pi i k/N} : 0 \le k < N\}\), realized by convex combinations of powers of an \(N\)-cycle.

\subsection{Proof of Theorem~2 for \texorpdfstring{\(D \ge 5\)}{D >= 5}}
\label{subsec:app-spectral-inclusion}

To establish the reverse inclusion \(\Omega_D(q) \subseteq \Theta_D\) for \(D \ge 5\), we consider a nonreal eigenpair \(\mathbf{T}^\top v = \lambda v\) and construct an invariant polygon generated by the components \(v_j\) and their scaled negatives \(-qv_j\). Near the positive real axis, a signed Dmitriev--Dynkin bound places \(\lambda\) inside the regular \(D\)-gon; at larger phases, any candidate outside \(\Theta_D\) yields a negative real point \(-a\) (\(a > q\)) in the convex hull of \(\{0, 1, \lambda, \lambda^2, \ldots\}\), forcing all negative generators \(-qv_j\) into the interior so that at most \(D\) vertices remain.

\begin{lemma}[Invariant polygons]
    For nonreal \(\lambda\), membership \(\lambda \in \Theta_N\) is equivalent to the existence of a nondegenerate polygon \(P \subset \mathbb{C}\) with at most \(N\) vertices such that \(\lambda P \subseteq P\). For any \(\mathbf{T} \in \mathcal{M}_D(q)\) and nonreal eigenpair \(\mathbf{T}^\top v = \lambda v\), the polygon
    \begin{equation}
        H \coloneq \operatorname{conv}\{v_j, -qv_j : 1 \le j \le D\}
        \label{eq:app-signed-invariant-polygon}
    \end{equation}
    contains \(0\) in its interior and satisfies \(\lambda H \subseteq H\).
    \label{lem:invariant-polygons}
\end{lemma}

\begin{proof}
    If \(Pv = \lambda v\) for an \(N \times N\) row-stochastic matrix \(P\) and nonreal \(\lambda\), each \(\lambda v_j\) is a convex combination of \(\{v_i\}\), so \(P_v \coloneq \operatorname{conv}\{v_1,\ldots,v_N\}\) satisfies \(\lambda P_v \subseteq P_v\). It is nondegenerate because a constant eigenvector has \(\lambda = 1\) and multiplication by nonreal \(\lambda\) rotates any nontrivial segment off its line. Conversely, expressing \(\lambda w_j\) for each vertex \(w_j\) of an invariant polygon \(P\) as a convex combination of vertices builds a row-stochastic matrix (whose transpose shares the same spectrum) with eigenvalue \(\lambda\).

    For \(\mathbf{T} \in \mathcal{M}_D(q)\) and nonreal \(\lambda\), the eigenvector \(v\) cannot be real up to an overall phase, so two components of \(v\) are \(\mathbb{R}\)-linearly independent. Their corresponding segments \([-qv_j, v_j]\) each contain \(0\) in their relative interior, so \(0 \in \operatorname{int}(H)\). By \cref{lem:admissible-classical-transfer},
    \begin{equation}
        \lambda v_j
        =
        \sum_{i=1}^D \mathbf{T}^+_{ij} v_i
        +
        \sum_{i=1}^D \left(q^{-1}\mathbf{T}^-_{ij}\right)(-qv_i)
        \in H,
        \label{eq:app-eigenvector-convex-combination}
    \end{equation}
    assigning any unused column weight to \(0 \in H\). Since \(-qH = \operatorname{conv}\{-qv_j, q^2 v_j\} \subseteq H\) (each \(q^2 v_j\) lies on \([0, v_j]\)), we also have \(\lambda(-qv_j) \in -qH \subseteq H\), and hence \(\lambda H \subseteq H\).
\end{proof}

\begin{lemma}[Signed Dmitriev--Dynkin bound]
    For \(D \ge 2\) and every \(\lambda \in \Omega_D(q)\),
    \begin{equation}
        |\Im\lambda| \le C_D(q)(1 - \Re\lambda),
        \qquad
        C_D(q)
        \coloneq
        \max\!\left\{
            \cot\frac{\pi}{D},\;
            \max_{\substack{
                2 \le k \le D\\
                1 \le m < k\\
                m\ \mathrm{odd}
            }}
            \frac{q^{1/k}\sin(m\pi/k)}{1 - q^{1/k}\cos(m\pi/k)}
        \right\}.
        \label{eq:app-general-signed-dd}
    \end{equation}
    In particular, \(C_D(q) = \cot(\pi/D)\) for all \(D \ge 5\) and \(0 < q \le 1/3\).
    \label{lem:signed-dd}
\end{lemma}

\begin{proof}
    Real eigenvalues satisfy \(|\lambda| \le 1\). For nonreal \(\lambda\), conjugation symmetry allows us to take \(\Im\lambda > 0\) and set \(t \coloneq \Im\lambda / (1 - \Re\lambda) > 0\). If \(-qv_j\) is a vertex of \(H\), then \(v_j\) must also be a vertex (otherwise scaling a nontrivial convex representation of \(v_j\) by \(-q\) would contradict extremality of \(-qv_j\) via \(-qH \subseteq H\)). From each distinct original vertex \(v_i\) of \(H\), select its next counterclockwise vertex on \(\partial H\), written \(a_i v_j\) with \(a_i \in \{1, -q\}\) (preferring \(a_i = 1\) when both representations exist). This defines a map on at most \(D\) original vertices and therefore contains a directed cycle of length \(k \le D\).

    Let \(\delta_i \in (0,\pi)\) be the counterclockwise angle along each selected edge of this cycle. Rotating coordinates so that \(v_i = r > 0\) and \(a_i v_j = s e^{i\delta_i}\) (\(s > 0\)), and writing \(\lambda = x + iy\), invariance \(\lambda v_i \in H\) implies that the planar cross product of the outgoing edge vector \(a_i v_j - v_i\) with the displacement \(\lambda v_i - v_i\) is nonnegative: \(r[y(s\cos\delta_i - r) + (1 - x)s\sin\delta_i] \ge 0\). Dividing by \(rsy > 0\) yields
    \begin{equation}
        \frac{|v_i|}{|a_i v_j|}
        \le
        \cos\delta_i + \frac{\sin\delta_i}{t}.
        \label{eq:app-polygon-edge-inequality}
    \end{equation}
    Let \(\nu\) be the number of negative factors (\(a_i = -q\)) along the cycle. Multiplying \cref{eq:app-polygon-edge-inequality} around the cycle cancels all \(|v_i|\) and leaves \(q^{-\nu}\) on the left, while the original vertex phases cancel and each negative factor contributes phase \(\pi\), giving \(e^{i\sum_i \delta_i} = (-1)^\nu\). Hence
    \begin{equation}
        q^{-\nu}
        \le
        \prod_{i=1}^k \left(\cos\delta_i + \frac{\sin\delta_i}{t}\right),
        \qquad
        \sum_{i=1}^k \delta_i = m\pi,
        \quad
        0 < m < k,
        \quad
        m \equiv \nu \pmod{2}.
        \label{eq:app-polygon-cycle}
    \end{equation}
    Each factor is positive, and on its positive interval
    \begin{equation}
        \frac{d^2}{d\delta^2}\ln\!\left(\cos\delta + \frac{\sin\delta}{t}\right)
        =
        -\frac{1 + t^{-2}}{(\cos\delta + \sin\delta/t)^2}
        < 0.
        \label{eq:app-cycle-log-concavity}
    \end{equation}
    By Jensen's inequality, \(q^{-\nu/k} \le \cos(m\pi/k) + t^{-1}\sin(m\pi/k)\), which rearranges to
    \begin{equation}
        t \le \frac{q^{\nu/k}\sin(m\pi/k)}{1 - q^{\nu/k}\cos(m\pi/k)}.
        \label{eq:app-cycle-dd-bound}
    \end{equation}
    For even \(\nu\), \(m \ge 2\) is even; because the right-hand side increases with the radial factor, replacing \(q^{\nu/k}\) by \(1\) gives \(t \le \cot(m\pi/2k) \le \cot(\pi/k) \le \cot(\pi/D)\). For odd \(\nu \ge 1\), monotonicity similarly replaces \(q^{\nu/k}\) by \(q^{1/k}\). Maximizing over both cases gives \cref{eq:app-general-signed-dd}.

    For \(k \ge 5\) and \(q \le 1/3\), we have \(q^{1/k} \le \cos(\pi/k)\), because \(k\ln\cos(\pi/k)\) increases with \(k\) (its derivative has the sign of \(\ln\cos u + u\tan u > 0\) for \(u = \pi/k \in (0,\pi/2)\)) and \(\cos^5(\pi/5) = (11 + 5\sqrt{5})/64 > 1/3\). For any \(r \le \cos(\pi/k)\) and \(\phi \in (0,\pi)\),
    \begin{equation}
        \frac{r\sin\phi}{1 - r\cos\phi} \le \cot\frac{\pi}{k}
        \quad\Longleftrightarrow\quad
        r\cos(\phi - \pi/k) \le \cos(\pi/k),
        \label{eq:app-cycle-threshold-comparison}
    \end{equation}
    which holds identically. The remaining signed cycles \(k = 2, 3, 4\) have maxima \(\sqrt{q}\), \(\sqrt{3}\,q^{1/3}/(2 - q^{1/3})\), and \(q^{1/4}/(\sqrt{2} - q^{1/4})\), all strictly smaller than \(4/3 < \cot(\pi/5)\) for \(q \le 1/3\). Therefore \(C_D(q) = \cot(\pi/D)\) for all \(D \ge 5\) and \(0 < q \le 1/3\).
\end{proof}

\begin{lemma}[Removing negative generators]
    For nonreal \(\lambda \in \Omega_D(q)\), if \(-a \in \operatorname{conv}\{0, 1, \lambda, \lambda^2, \ldots\}\) with \(a > q\), then \(\lambda \in \Theta_D\).
    \label{lem:negative-generator-removal}
\end{lemma}

\begin{proof}
    Each power \(0, 1, \lambda, \lambda^2, \ldots\) preserves \(H\) under multiplication, so convexity yields \(-aH \subseteq H\). Since \(0 \in \operatorname{int}(H)\) and \(0 < q/a < 1\), every negative generator \(-qv_j = (q/a)(-av_j)\) lies in \(\operatorname{int}(H)\). All vertices of \(H\) therefore come from the \(D\) original components \(v_j\), whence \(\lambda \in \Theta_D\) by \cref{lem:invariant-polygons}.
\end{proof}

\begin{proof}[Proof of \cref{thm:region} for \(D \ge 5\)]
    We have already shown \(\Theta_D \subseteq \Omega_D(q)\). Suppose for contradiction that \(\lambda \in \Omega_D(q) \setminus \Theta_D\). Because \([-1,1] \subseteq \Theta_D\) and both regions are conjugation symmetric, write \(\lambda = \rho e^{i\theta}\) with \(0 < \theta < \pi\). Since the regular \(D\)-gon lies in \(\Theta_D\), we must have \(\rho > c_D \coloneq \cos(\pi/D)\). We cover \((0,\pi)\) in four angular intervals.

    \emph{Interval 1: \(0 < \theta \le 2\pi/D\).} By \cref{lem:signed-dd}, \(\Im\lambda \le (1 - \Re\lambda)\cot(\pi/D)\), placing \(\lambda\) on the origin side of the first edge of the regular \(D\)-gon (connecting \(1\) to \(e^{2\pi i/D}\)). Hence \(\lambda\) lies inside that polygon, a contradiction.

    \emph{Interval 2: \(2\pi/D \le \theta \le \pi/2\).} Set \(k \coloneq \lceil \pi/\theta \rceil \le \lceil D/2 \rceil \le (D + 1)/2\). Then \(\lambda^{k-1}\) and \(\lambda^k\) straddle the negative real axis. Shortening \(\lambda^{k-1}\) toward \(0\) to radius \(\rho^k\), the equal-radius chord meets the negative axis at \(-a\) with
    \begin{equation}
        a
        \ge \rho^k \cos(\theta/2)
        > \frac{c_D^{(D+1)/2}}{\sqrt{2}}
        \ge \frac{\cos^3(\pi/5)}{\sqrt{2}}
        > \frac{1}{3} \ge q,
        \label{eq:app-middle-angle-chord}
    \end{equation}
    where \(c_D^{(D+1)/2}\) increases with \(D\) because its logarithmic derivative has the sign of \(\ln\cos t + (1 + 1/D)t\tan t > 0\) at \(t = \pi/D\). \Cref{lem:negative-generator-removal} gives a contradiction.

    \emph{Interval 3: \(\pi/2 \le \theta \le 3\pi/4\).} The chord from \(\lambda\) to \(\lambda^2\) meets the negative real axis at \(-a_{12}\), where (setting the imaginary part of the convex combination to zero)
    \begin{equation}
        a_{12}(\rho,\theta) = \frac{\rho^2}{1 - 2\rho\cos\theta}.
        \label{eq:app-chord-12}
    \end{equation}
    Because the regular pentagon lies in \(\Theta_D\), the excluded point lies strictly beyond its edge with outward normal \(e^{3\pi i/5}\), so
    \begin{equation}
        \left|\lambda + \frac{1}{3}\right|
        \ge \Re\!\left[\left(\lambda + \frac{1}{3}\right)e^{-3\pi i/5}\right]
        > \cos\frac{\pi}{5} + \frac{1}{3}\cos\frac{3\pi}{5}
        = \frac{2 + \sqrt{5}}{6} > \frac{2}{3}.
        \label{eq:app-pentagon-distance}
    \end{equation}
    Squaring gives \(\rho^2 > (1 - 2\Re\lambda)/3\), hence \(a_{12} > 1/3 \ge q\), contradicting \cref{lem:negative-generator-removal}.

    \emph{Interval 4: \(3\pi/4 \le \theta < \pi\).} Set \(h \coloneq -\cos\theta \in [1/\sqrt{2}, 1)\). The chord from \(\lambda\) to \(\lambda^4\) meets the negative real axis at \(-a_{14}\), with
    \begin{equation}
        a_{14}(\rho,\theta) = \frac{\rho^4(4h^2 - 1)}{1 + 4\rho^3 h(2h^2 - 1)},
        \label{eq:app-chord-14}
    \end{equation}
    which increases with \(\rho\). At \(c \coloneq \cos(\pi/5)\), the condition \(a_{14}(c,\theta) > 1/3\) is equivalent to \(g(h) > 0\), where
    \begin{equation}
        g(h) \coloneq 3c^4(4h^2 - 1) - 1 - 4c^3 h(2h^2 - 1).
        \label{eq:app-pentagon-comparison-polynomial}
    \end{equation}
    This cubic is strictly concave on \([1/\sqrt{2}, 1)\), since \(g''(h) = 24c^3(c - 2h) < 0\), and positive at both endpoints:
    \begin{equation}
        g(1/\sqrt{2}) = \frac{-11 + 9\sqrt{5}}{32} > 0,
        \qquad
        g(1) = \frac{-1 + 11\sqrt{5}}{32} > 0.
        \label{eq:app-pentagon-comparison-endpoints}
    \end{equation}
    Thus \(a_{14} > 1/3 \ge q\), giving a final contradiction via \cref{lem:negative-generator-removal}. Therefore \(\Omega_D(q) = \Theta_D\) for all \(D \ge 5\) and \(0 < q \le 1/3\).
\end{proof}

\subsection{Visibility density and sharpness}
\label{subsec:app-attainability}

The inclusion \(\Theta_D \subseteq \Omega_D(q)\) uses column-stochastic matrices, for which the trace boundary yields the trivial sequence \(f_m = 1\). We now show that eigenvalues visible in \(f_m = \mathbf{1}^\top \mathbf{T}^m \bm{\pi}\) are nonetheless dense in \(\Omega_D(q)\), and that the slope constants \(C_D(q)\) are sharp over visible poles.

\begin{lemma}[Density of visible poles]
    Let \(\mathcal{V}_D(q)\) denote the set of visible poles of \(f_m = \mathbf{1}^\top \mathbf{T}^m \bm{\pi}\) as \(\mathbf{T}\) ranges over \(\mathcal{M}_D(q)\) and \(\bm{\pi}\) over probability vectors. Then
    \begin{equation}
        \overline{\mathcal{V}_D(q)} = \Omega_D(q).
        \label{eq:app-visibility-density}
    \end{equation}
    \label{lem:visibility-density}
\end{lemma}

\begin{proof}
    Fix any \(\mathbf{T} \in \mathcal{M}_D(q)\) and a diagonal matrix \(W = \operatorname{diag}(w_1,\ldots,w_D)\) with distinct \(w_j \in (0,1)\). Then \(\mathbf{T}(t) \coloneq (1 - t)\mathbf{T} + tW \in \mathcal{M}_D(q)\) for all \(t \in [0,1]\). Choose \(\bm{\pi} = \mathbf{1}/D\) and form the observability and reachability matrices
    \begin{equation}
        \mathsf{O}(t) \coloneq
        \begin{pmatrix}
            \mathbf{1}^\top\\
            \mathbf{1}^\top \mathbf{T}(t)\\
            \vdots\\
            \mathbf{1}^\top \mathbf{T}(t)^{D-1}
        \end{pmatrix},
        \qquad
        \mathsf{R}(t) \coloneq
        \begin{pmatrix}
            \bm{\pi} & \mathbf{T}(t)\bm{\pi} & \cdots & \mathbf{T}(t)^{D-1}\bm{\pi}
        \end{pmatrix}.
        \label{eq:app-visibility-test-matrices}
    \end{equation}
    The determinants \(\det\mathsf{O}(t)\), \(\det\mathsf{R}(t)\), and the discriminant of \(\det[z\id - \mathbf{T}(t)]\) are polynomials in \(t\). At \(t = 1\), \(\mathsf{O}(1)\) and \(\mathsf{R}(1)\) are Vandermonde matrices (up to the factor \(1/D\)) with nonzero determinants, and the eigenvalues \(w_j\) are distinct; hence these three polynomials have only finitely many zeros. A right eigenvector orthogonal to \(\mathbf{1}^\top\) lies in \(\ker\mathsf{O}(t)\), and a left eigenvector orthogonal to \(\bm{\pi}\) annihilates \(\mathsf{R}(t)\). Taking \(t \downarrow 0\) away from the finitely many zeros gives simple eigenvalues with nonzero left and right overlaps, so every eigenvalue of \(\mathbf{T}(t)\) is visible. Continuity of polynomial roots yields \(\Omega_D(q) \subseteq \overline{\mathcal{V}_D(q)}\) (including for defective \(\mathbf{T}\)), while \(\mathcal{V}_D(q) \subseteq \Omega_D(q)\) and compactness of \(\Omega_D(q)\) give equality.
\end{proof}

Although visible poles are dense in \(\Omega_D(q)\), unit-circle eigenvalues other than \(1\) are never visible under the fixed trace boundary. Indeed, for \(q < 1\) and a unit-modulus eigenpair \(\mathbf{T}v = \lambda v\), the chain \(\|v\|_1 = \|\mathbf{T}v\|_1 \le \sum_j (\sum_i |\mathbf{T}_{ij}|)|v_j| \le \|v\|_1\) together with \cref{eq:app-signed-column-budget} forces every column \(j\) in the support of \(v\) to be nonnegative and column-stochastic. Summing entries then gives \(\mathbf{1}^\top(\mathbf{T}v) = \mathbf{1}^\top v\), so \((\lambda - 1)\mathbf{1}^\top v = 0\). Because power boundedness excludes unit-circle Jordan blocks, every \(\lambda \ne 1\) on the unit circle has zero trace overlap (whereas general joint readout in \cref{subsec:app-correlated-boundaries} can expose additional modes).

Finally, we verify that the slope bound \(C_D(q)\) in \cref{lem:signed-dd} is sharp as a supremum over visible poles. For \(k \ge 2\), the signed \(k\)-cycle
\begin{equation}
    B_k e_j = e_{j+1} \quad (j < k),
    \qquad
    B_k e_k = -q e_1
    \label{eq:app-signed-cycle}
\end{equation}
lies in \(\mathcal{M}_k(q)\) with characteristic polynomial \(z^k + q\) and simple eigenvalues \(\mu = q^{1/k} e^{im\pi/k}\) (\(m = 1, 3, \ldots, 2k - 1\)), attaining every signed-cycle ratio in \cref{eq:app-general-signed-dd}. For \(\bm{\pi} = e_1\), right and left eigenvectors are \((\mu^{k-1},\ldots,\mu,1)^\top\) and \((1,\mu,\ldots,\mu^{k-1})\), with nonzero trace overlap \(\sum_{j=0}^{k-1}\mu^j = (-q - 1)/(\mu - 1)\) and preparation overlap \(1\), so all roots are visible. To approach the stochastic bound \(\cot(\pi/D)\) visibly for \(D \ge 3\), replace \(-q\) in \(B_D\) by \(1 - \varepsilon\) (\(0 < \varepsilon < 1\)). The resulting simple eigenvalues \((1 - \varepsilon)^{1/D} e^{2\pi i j/D}\) have nonzero trace overlap \(-\varepsilon/(\mu - 1)\) and preparation overlap \(1\), and as \(\varepsilon \downarrow 0\) the leading conjugate pair approaches slope \(\cot(\pi/D)\). Adjoining unused states embeds shorter signed cycles into \(\mathcal{M}_D(q)\), proving that \(C_D(q)\) is sharp over \(\mathcal{V}_D(q)\).

\subsection{Small-state exceptions and memory bounds}
\label{subsec:app-memory-bounds}

\Cref{tab:app-classical-regions-and-slopes} collects the exact spectral regions, stochastic enclosures, and sharp Dmitriev--Dynkin slope constants \(C_D(q)\) for all \(D \ge 1\) and \(0 < q \le 1/3\), setting \(C_1(q) = 0\) because all one-state eigenvalues are real.

\begin{table}[t]
    \caption{Exact classical RB eigenvalue regions, stochastic enclosures, and sharp visible-pole slope constants \(C_D(q)\) for \(0 < q \le 1/3\).}
    \label{tab:app-classical-regions-and-slopes}
    \renewcommand{\arraystretch}{1.4}
    \begin{tabular}{@{}c@{\qquad}l@{\qquad}l@{}}
        \hline\hline
        \(D\) & Region or enclosure & \(C_D(q)\) \\
        \hline
        \(1\) & \(\Omega_1(q) = [-q, 1] \subseteq \Theta_2\) & \(0\) \\
        \(2\) & Exact region in \cref{eq:app-two-state-region}; \(\Omega_2(q) \subseteq \Theta_3\) & \(\sqrt{q}\) \\
        \(3\) & \(\Omega_3(q) \subseteq \Theta_4\); \(\Omega_3(q) = \Theta_3\) if \(q \le 1/8\) & \(\max\!\left\{\dfrac{1}{\sqrt{3}}, \dfrac{\sqrt{3}\,q^{1/3}}{2 - q^{1/3}}\right\}\) \\
        \(4\) & \(\Omega_4(q) \subseteq \Theta_5\); \(\Omega_4(q) = \Theta_4\) if \(q \le 1/4\) & \(\max\!\left\{1, \dfrac{q^{1/4}}{\sqrt{2} - q^{1/4}}\right\}\) \\
        \(\ge 5\) & \(\Omega_D(q) = \Theta_D\) & \(\cot(\pi/D)\) \\
        \hline\hline
    \end{tabular}
\end{table}

\emph{One and two states.}
For \(D = 1\), \cref{lem:admissible-classical-transfer} immediately gives \(\Omega_1(q) = [-q, 1] \subseteq \Theta_2\). For \(D = 2\), the exact region is
\begin{equation}
    \Omega_2(q)
    =
    [-1, 1] \cup \bigl\{x + iy : -q \le x \le 1,\; |y| \le \sqrt{q}\,h_q(x)\bigr\},
    \qquad
    h_q(x) \coloneq \min\{1 - x, 1 + x/q\}.
    \label{eq:app-two-state-region}
\end{equation}
To verify the nonreal boundary, write \(\mathbf{T} = \left(\begin{smallmatrix} a & b \\ c & e \end{smallmatrix}\right)\). The column budgets enforce \(a, e \in [-q, 1]\), leaving at most \(h_q(a)\) and \(h_q(e)\) for the off-diagonal entries in columns \(1\) and \(2\), respectively. For a nonreal eigenvalue \(x + iy\) (\(y \ne 0\)), we have \(x = (a + e)/2\), \(bc < 0\), and
\begin{equation}
    y^2 = -bc - \frac{(a - e)^2}{4},
    \qquad
    -bc \le q\,h_q(a)h_q(e).
    \label{eq:app-two-state-upper-bound}
\end{equation}
Concavity of \(h_q\) and the arithmetic--geometric mean inequality give \(h_q(a)h_q(e) \le h_q(x)^2\), so \(|y| \le \sqrt{q}\,h_q(x)\). Every permitted height is attained by
\begin{equation}
    \mathbf{T}
    =
    \begin{pmatrix}
        x & -q\alpha h_q(x)\\
        \alpha h_q(x) & x
    \end{pmatrix},
    \qquad
    0 \le \alpha \le 1,
    \label{eq:app-two-state-realization}
\end{equation}
while the real interval \([-1,1]\) is realized by nonnegative scaled two-cycles. The nonreal part of \cref{eq:app-two-state-region} is the kite with vertices \(1, \pm i\sqrt{q}, -q\), which lies inside the regular triangle \(\Theta_3\) for \(q \le 1/3\), giving \(\Omega_2(q) \subseteq \Theta_3\) (strict inclusion, as is \(\Omega_1(q) \subseteq \Theta_2\)).

\emph{Four-state comparison.}
Both the three-state enclosure and the four-state equality for \(q \le 1/4\) follow from the implication: for \(D \le 4\) and \(q \le 1/3\),
\begin{equation}
    \lambda \in \Omega_D(q)
    \quad\text{and}\quad
    |\Im\lambda| \le 1 - \Re\lambda
    \qquad\Longrightarrow\qquad
    \lambda \in \Theta_4.
    \label{eq:app-four-state-comparison}
\end{equation}
Suppose otherwise, and write \(\lambda = \rho e^{i\theta}\) with \(0 < \theta < \pi\). For \(0 < \theta \le \pi/2\), \(|\Im\lambda| \le 1 - \Re\lambda\) places \(\lambda\) inside the regular square \(\operatorname{conv}\{1, i, -1, -i\} \subseteq \Theta_4\). For \(\pi/2 \le \theta \le 2\pi/3\), the regular triangle has radial boundary \(r = (\cos\theta + \sqrt{3}\sin\theta)^{-1}\); an excluded point has \(\rho > r\). At this boundary, \(a_{12}(r,\theta) \ge 1/3\) in \cref{eq:app-chord-12}, since clearing denominators reduces \(3r^2 - (1 - 2r\cos\theta) \ge 0\) to \(4\cos^2\theta \ge 0\). Because \(a_{12}\) increases with \(\rho\), \(a_{12}(\rho,\theta) > 1/3 \ge q\), so \cref{lem:negative-generator-removal} gives \(\lambda \in \Theta_D \subseteq \Theta_4\), a contradiction.

For the remaining rays \(2\pi/3 \le \theta < \pi\), consider the row-stochastic family
\begin{equation}
    R_\beta
    \coloneq
    \begin{pmatrix}
        0 & 1 & 0 & 0\\
        \beta & 0 & 1 - \beta & 0\\
        1 - \beta & 0 & 0 & \beta\\
        0 & 0 & 1 & 0
    \end{pmatrix},
    \qquad
    0 \le \beta \le 1,
    \label{eq:app-four-state-stochastic-family}
\end{equation}
whose characteristic polynomial is
\begin{equation}
    \det(z\id - R_\beta)
    =
    (z^2 - \beta)^2 - (1 - \beta)^2 z
    =
    (z - 1)\bigl[z^3 + z^2 + (1 - 2\beta)z - \beta^2\bigr].
    \label{eq:app-four-state-family-polynomial}
\end{equation}
Parameterizing \(r \coloneq b^2 - b + 1\) and \(\beta \coloneq br\) for \(0 \le b \le 1\), the cubic factor becomes \((z - b^2)[z^2 + (1 + b^2)z + r^2]\), whose upper-half-plane root \(z_b = x_b + i y_b \in \Theta_4\) has
\begin{equation}
    x_b = -\frac{1 + b^2}{2},
    \qquad
    |z_b| = r,
    \qquad
    y_b = \frac{1 - b}{2}\sqrt{3b^2 - 2b + 3}.
    \label{eq:app-four-state-family-roots}
\end{equation}
Its argument increases strictly from \(2\pi/3\) to \(\pi\), since \(d[(1 + b^2)/r]/db = (1 - b^2)/r^2 > 0\) for \(b < 1\). By star-shapedness of \(\Theta_4\), any excluded point \(\lambda = \rho e^{i\theta}\) on the ray through \(z_b\) must satisfy \(\rho > r\).

For \(2\pi/3 \le \theta \le 3\pi/4\), the chord joining \(\lambda^2\) and \(\lambda^4\) meets the negative real axis at \(-a_{24}\), where
\begin{equation}
    a_{24}(\rho,\theta) = \frac{\rho^4}{1 - 2\rho^2\cos(2\theta)},
    \label{eq:app-chord-24}
\end{equation}
which increases with \(\rho\). At the family point \(z_b\), \(a_{24}(r,\theta) > 1/3\) is equivalent to \(p(b) \coloneq 3r^4 - 1 - 2r^2 + (1 + b^2)^2 > 0\). Since \(\cos\theta = -5/6 < -1/\sqrt{2}\) already at \(b = 1/2\), this interval corresponds to \(0 \le b < 1/2\). Substituting \(b = t/[2(1 + t)]\) (\(t \ge 0\)) yields a polynomial with strictly positive coefficients:
\begin{equation}
    (1 + t)^8\, p\!\left(\frac{t}{2(1 + t)}\right)
    =
    1 + 4t + \frac{13}{2}t^2 + \frac{11}{2}t^3 + \frac{7}{2}t^4 + \frac{7}{2}t^5 + \frac{111}{32}t^6 + \frac{59}{32}t^7 + \frac{99}{256}t^8 > 0.
    \label{eq:app-four-state-positive-polynomial}
\end{equation}
For \(3\pi/4 \le \theta < \pi\) (where \(b > 0\)), we use \(a_{14}\) from \cref{eq:app-chord-14}. At \(z_b\), comparing \(a_{14}(r,\theta)\) with \(1/3\) has positive denominator and numerator
\begin{equation}
    3\bigl(4r^2 x_b^2 - r^4\bigr) - 1 + 8x_b^3 - 4r^2 x_b
    =
    2br\bigl[(1 - b)^4 + 2b^4\bigr] > 0.
    \label{eq:app-four-state-factorization}
\end{equation}
Because \(a_{14}\) increases with \(\rho\), every excluded point in both intervals yields \(a > 1/3 \ge q\), contradicting \cref{lem:negative-generator-removal} and establishing \cref{eq:app-four-state-comparison}.

\emph{Three and four states.}
Evaluating the finite maximum in \cref{lem:signed-dd} gives the constants \(C_3(q)\) and \(C_4(q)\) in \cref{tab:app-classical-regions-and-slopes}. In particular, \(C_3(q) < 1\) for all \(q \le 1/3\), so \cref{eq:app-four-state-comparison} gives \(\Omega_3(q) \subseteq \Theta_4\). For \(q \le 1/4\), \(C_4(q) = 1\), so \cref{eq:app-four-state-comparison} gives \(\Omega_4(q) = \Theta_4\); for \(1/4 < q \le 1/3\), nesting gives \(\Omega_4(q) \subseteq \Omega_5(q) = \Theta_5\).

When \(q \le 1/8\), we also obtain \(\Omega_3(q) = \Theta_3\). Indeed, \(C_3(q) = \cot(\pi/3)\) covers the regular triangle for \(0 < \theta \le 2\pi/3\). On the remaining rays \(2\pi/3 \le \theta < \pi\), its left edge \(\Re z = -1/2\) has radius \(r = -1/(2\cos\theta)\); \cref{eq:app-chord-24} gives \(a_{24}(r,\theta) = r^2/2 \ge 1/4\) on \([2\pi/3, 3\pi/4]\), and \cref{eq:app-chord-14} gives \(a_{14}(r,\theta) = r^2/2 \ge 1/8\) on \([3\pi/4, \pi)\). Since both increase strictly with radius, any point outside \(\Theta_3\) yields \(a > 1/8 \ge q\), contradicting \cref{lem:negative-generator-removal}.

This completes the proof of \cref{thm:region}. For \(d \ge 3\), the physical value \(q = (d^2 - 1)^{-1} \le 1/8\) yields \(\Omega_D = \Theta_D\) for all \(D \ge 3\). For a single qubit (\(q = 1/3\)), the exact boundaries of \(\Omega_3(1/3)\) and \(\Omega_4(1/3)\) remain open, but their smallest containing stochastic regions \(\Theta_4\) and \(\Theta_5\) cannot be reduced: the signed three- and four-cycles of \cref{eq:app-signed-cycle} violate the ordinary \(D\)-state Dmitriev--Dynkin inequality whenever \(q > 1/8\) and \(q > 1/4\), respectively.

\emph{Classical memory certificates.}
By \cref{lem:visible-poles}, every visible pole \(\lambda \in \spec_{\mathrm{vis}}(\vec{f})\) must appear in every exact classical realization. Nesting and \cref{thm:region} therefore give the full-region certificate:
\begin{equation}
    \lambda \notin \Theta_N
    \quad\Longrightarrow\quad
    D_\RB(\vec{f}) \ge N + 1
    \label{eq:app-full-region-memory-certificate}
\end{equation}
for all \(N \ge 5\) (and \(N \ge 3\) when \(d \ge 3\)). For a nonreal pole with slope \(t_\lambda \coloneq |\Im\lambda|/(1 - \Re\lambda)\), a candidate state count \(D\) is excluded whenever \(t_\lambda > C_D(q)\). Since \(C_D(q)\) is nondecreasing in \(D\), the smallest \(D\) satisfying \(C_D(q) \ge t_\lambda\) lower-bounds \(D_\RB(\vec{f})\). Whenever \(C_D(q) = \cot(\pi/D)\), this reduces to the closed-form bound \(D_\RB(\vec{f}) \ge \DD(\lambda)\) of \cref{eq:classical-certificate}. For a single qubit, \(\DD(\lambda) \ge 6\) implies \(t_\lambda > \cot(\pi/5) = C_5(1/3)\) and excludes all \(D \le 5\); for \(d \ge 3\), \(\DD(\lambda) \ge 4\) implies \(t_\lambda > \cot(\pi/3) = C_3(q)\) and excludes all \(D \le 3\). Below these thresholds, the exact constants \(C_D(q)\) in \cref{tab:app-classical-regions-and-slopes} apply. Full-region exclusion via \cref{eq:app-full-region-memory-certificate} can be strictly stronger at phases away from \(1\), and both single-pole tests are necessary conditions: jointly realizing multiple poles, multiplicities, and weights can require additional classical states.

\section{Detuned Ising construction and resolution limits}
\label{sec:app-separation}

Here we derive the exact \(3 \times 3\) RB transfer matrix and perturbative spectral expansions used in the proof of \cref{thm:separation}, analyze the detuning, dephasing, and reset controls in \cref{fig:nm-rb-regions}(c), and establish the experimental resolution limits.

\subsection{Exact transfer matrix and perturbative spectrum}
\label{subsec:app-ising-transfer}

Write the detuned Ising Hamiltonian of \cref{eq:detuned-ising} in the general form
\begin{equation}
    H = a\,I_S \otimes X_E + Z_S \otimes (b\,Z_E + \delta\,I_E),
    \label{eq:app-detuned-ising-hamiltonian}
\end{equation}
where \cref{eq:detuned-ising} corresponds to \(a = \pi/4\), \(b = 1/2\), and \(\delta = 1/4\). Both \(S\) and \(E\) are prepared in \(\ket{0}\), and measuring \(\ketbra{0}{0}\) on \(S\) gives \(F_m = (1 + f_m)/2\). Conditioned on the \(\pm 1\) eigenvalue of \(Z_S\), the environment evolves under
\begin{equation}
    U_\pm
    =
    e^{\mp i\delta\tau}
    \left[
        \cos(\omega\tau)I_E
        - i\frac{\sin(\omega\tau)}{\omega}(a X_E \pm b Z_E)
    \right],
    \label{eq:app-conditional-environment-unitaries}
\end{equation}
where \(\omega \coloneq \sqrt{a^2 + b^2}\), \(\alpha \coloneq a/\omega\), and \(\beta \coloneq b/\omega\). Setting \(K_0 \coloneq (U_+ + U_-)/2\) and \(K_1 \coloneq i(U_+ - U_-)/2\) decomposes the joint unitary \(U_\tau = e^{-i\tau H}\) as
\begin{equation}
    U_\tau = I_S \otimes K_0 - i Z_S \otimes K_1,
    \qquad
    K_x = u_x I_E - i v_x X_E + w_x Z_E,
    \label{eq:app-ising-kraus-decomposition}
\end{equation}
with real coefficients
\begin{equation}
    \begin{aligned}
        (u_0, u_1) &= \cos(\omega\tau)\bigl(\cos(\delta\tau),\, \sin(\delta\tau)\bigr),\\
        (v_0, v_1) &= \alpha\sin(\omega\tau)\bigl(\cos(\delta\tau),\, \sin(\delta\tau)\bigr),\\
        (w_0, w_1) &= \beta\sin(\omega\tau)\bigl(-\sin(\delta\tau),\, \cos(\delta\tau)\bigr).
    \end{aligned}
    \label{eq:app-ising-kraus-coefficients}
\end{equation}
Applying the branch-map decomposition of \cref{subsec:app-branch-maps} (the phase \(-i\) on \(Z_S\) cancels upon conjugation) gives
\begin{equation}
    \mathcal{E}_x[R] = K_x R K_x^\dagger,
    \qquad
    \mathcal{E}_\RB[R] = K_0 R K_0^\dagger - \frac{1}{3} K_1 R K_1^\dagger.
    \label{eq:app-ising-quality-map}
\end{equation}

For any operator \(K = u I_E - i v X_E + w Z_E\) with real \(u, v, w\), Pauli multiplication yields \(K^\dagger X_E K = K X_E K^\dagger = (u^2 + v^2 - w^2) X_E\). By the adjoint identity, \(K R K^\dagger\) is trace-orthogonal to \(X_E\) whenever \(R\) is, so both branch maps preserve the three-dimensional subspace \(\mathcal{V} \coloneq \operatorname{span}\{I_E, Y_E, Z_E\}\) containing \(\rho_E = (I_E + Z_E)/2\). In the ordered coordinates \(R = (r_I I_E + r_Y Y_E + r_Z Z_E)/2\) (where \(\Tr R = r_I\)), the map \(R \mapsto K R K^\dagger\) on \(\mathcal{V}\) has matrix
\begin{equation}
    \mathsf{M}(u, v, w)
    \coloneq
    \begin{pmatrix}
        u^2 + v^2 + w^2 & 2vw & 2uw\\
        -2vw & u^2 - v^2 - w^2 & -2uv\\
        2uw & 2uv & u^2 - v^2 + w^2
    \end{pmatrix}.
    \label{eq:app-single-kraus-bloch-matrix}
\end{equation}
The exact RB transfer matrix on \(\mathcal{V}\) is therefore
\begin{equation}
    \mathbf{M}_\tau
    =
    \mathsf{M}(u_0, v_0, w_0) - \frac{1}{3}\mathsf{M}(u_1, v_1, w_1),
    \label{eq:app-exact-ising-transfer}
\end{equation}
while the complementary \(X_E\) mode satisfies \(\mathcal{E}_\RB[X_E] = \xi_\tau X_E\) with \(\xi_\tau = u_0^2 + v_0^2 - w_0^2 - \frac{1}{3}(u_1^2 + v_1^2 - w_1^2)\) and has zero overlap with both \(\rho_E\) and \(\id_E\). Writing \(v_0 = (1, 0, 1)^\top\) and \(e_0 = (1, 0, 0)^\top\), the exact contrast is \(f_m(\tau) = e_0^\top \mathbf{M}_\tau^m v_0\). Whenever the three eigenvalues \(\{\lambda_0, \lambda_+, \lambda_-\}\) of \(\mathbf{M}_\tau\) are distinct, contracting the Lagrange spectral projectors gives the exact mode weights
\begin{equation}
    p_j
    =
    \frac{f_2 - (\lambda_k + \lambda_\ell) f_1 + \lambda_k \lambda_\ell}{(\lambda_j - \lambda_k)(\lambda_j - \lambda_\ell)},
    \qquad
    \{j, k, \ell\} = \{0, +, -\}.
    \label{eq:app-exact-ising-residues}
\end{equation}

To derive the small-\(\tau\) expansions in \cref{eq:ising-spectrum} at \((a, b, \delta) = (\pi/4, 1/2, 1/4)\), expand \cref{eq:app-exact-ising-transfer} as \(\mathbf{M}_\tau = \id + \tau L + \tau^2 Q + O(\tau^3)\), where
\begin{equation}
    L =
    \begin{pmatrix}
        0 & 0 & 0\\
        0 & 0 & -\pi/2\\
        0 & \pi/2 & 0
    \end{pmatrix},
    \qquad
    Q =
    \begin{pmatrix}
        -5/12 & 0 & -1/3\\
        0 & -\pi^2/8 - 1/4 & 0\\
        -1/3 & 0 & -\pi^2/8 - 5/12
    \end{pmatrix}.
    \label{eq:app-ising-expansion-matrices}
\end{equation}
The rescaled operator \(L_\tau \coloneq (\mathbf{M}_\tau - \id)/\tau = L + \tau Q + O(\tau^2)\) extends analytically to \(L\) at \(\tau = 0\), with simple limiting eigenvalues \(\nu_0(0) = 0\) and \(\nu_\pm(0) = \pm i\pi/2\); the eigenvalues of \(\mathbf{M}_\tau\) are \(\lambda_j = 1 + \tau\nu_j(\tau)\). For the real mode, both limiting eigenvectors are \(e_0\); for the conjugate pair, biorthogonal limiting eigenvectors satisfying \(\ell_\pm^{(0)\top} r_\pm^{(0)} = 1\) are
\begin{equation}
    r_\pm^{(0)} =
    \begin{pmatrix}
        0\\ 1\\ \mp i
    \end{pmatrix},
    \qquad
    \ell_\pm^{(0)\top} = \frac{1}{2}\begin{pmatrix} 0 & 1 & \pm i \end{pmatrix}.
    \label{eq:app-ising-limiting-eigenvectors}
\end{equation}
First-order perturbation theory gives \(\nu_j(\tau) = \nu_j(0) + \tau\,\ell_j^{(0)\top} Q r_j^{(0)} + O(\tau^2)\), yielding \(Q_{II} = -5/12\) for the real mode and \((Q_{YY} + Q_{ZZ})/2 = -\pi^2/8 - 1/3\) for the conjugate pair, which recovers the eigenvalue expansions in \cref{eq:ising-spectrum}.

For the mode weights \(p_j = (e_0^\top r_j)(\ell_j^\top v_0)\) with perturbed biorthogonal eigenvectors approaching \cref{eq:app-ising-limiting-eigenvectors}, the vanishing first row of \(L\) implies from \(e_0^\top L_\tau r_\pm = \nu_\pm(\tau) e_0^\top r_\pm\) that
\begin{equation}
    e_0^\top r_\pm
    = \frac{\tau Q_{IZ}(\mp i)}{\nu_\pm(0)} + O(\tau^2)
    = \frac{2\tau}{3\pi} + O(\tau^2),
    \qquad
    \ell_\pm^\top v_0 = \pm\frac{i}{2} + O(\tau).
    \label{eq:app-ising-residue-overlaps}
\end{equation}
Multiplying these overlaps gives \(p_\pm = \pm i\tau/(3\pi) + O(\tau^2)\), and \(p_0 + p_+ + p_- = f_0 = 1\) gives \(p_0 = 1 + O(\tau^2)\), matching \cref{eq:ising-spectrum}. For all sufficiently small \(\tau > 0\), all three eigenvalues are distinct and have nonzero weights, so \(r_{\mathrm{lin}}(\vec{f}) = 3\), while \((1 - \Re\lambda_+)/|\Im\lambda_+| = [(\pi^2/4 + 2/3)/\pi]\tau + O(\tau^2)\) yields the diverging bound \(D_\RB[\vec{f}(\tau)] \ge \DD(\lambda_+) = \frac{12\pi^2}{3\pi^2 + 8}\tau^{-1} + O(1)\) of \cref{thm:separation}. At the finite durations plotted in \cref{fig:nm-rb-regions}(b) and (d), evaluating \cref{eq:app-exact-ising-transfer} directly gives \(\DD(\lambda_+) = 32, 16, 8\) at \(\tau = 0.1, 0.2, 0.4\), respectively.

\subsection{Detuning, dephasing, and reset controls}
\label{subsec:app-ising-controls}

\Cref{fig:nm-rb-regions}(c) compares the detuned Ising model at \(\tau = 0.1\) against two physical controls isolating state-dependent fault rates and environmental coherence.

\emph{Removing the detuning.}
Setting \(\delta = 0\) in \cref{eq:app-detuned-ising-hamiltonian} gives \(K_0 = \cos(\omega\tau)I_E - i\alpha\sin(\omega\tau)X_E\) and \(K_1 = \beta\sin(\omega\tau)Z_E\), so
\begin{equation}
    \mathcal{E}_1^\dagger[\id_E] = \beta^2\sin^2(\omega\tau)\,\id_E,
    \qquad
    f_m = \left[1 - \frac{4}{3}\beta^2\sin^2(\omega\tau)\right]^m.
    \label{eq:app-no-detuning-control}
\end{equation}
The branch-\(1\) probability is independent of the environment state, so \cref{prop:rb-blindness} applies and the twirled bulk process factorizes into an i.i.d.\ depolarizing channel (\cref{eq:app-iid-branch-weights}) despite ongoing \(SE\) coupling. With \(\delta \ne 0\),
\begin{equation}
    \mathcal{E}_1^\dagger[\id_E]
    =
    (u_1^2 + v_1^2 + w_1^2)I_E + 2v_1 w_1 Y_E + 2u_1 w_1 Z_E,
    \label{eq:app-detuning-state-dependent-rate}
\end{equation}
making the fault rate state-dependent; through \(\mathcal{E}_\RB^\dagger[\id_E] = \id_E - \frac{4}{3}\mathcal{E}_1^\dagger[\id_E]\), the \(Z_E\) term produces the leading trace coupling \(Q_{IZ} = -1/3\) in \cref{eq:app-ising-expansion-matrices}.

\emph{Complete environment dephasing.}
Applying \(\Delta_Z[R] \coloneq (R + Z_E R Z_E)/2\) after every interaction gives branch maps \(\mathcal{E}_x^\Delta = \Delta_Z \circ \mathcal{E}_x\). Because \(\rho_E = \ketbra{0}{0}\) is diagonal in the \(Z_E\) basis, the conditional environment states remain diagonal at every step, with populations evolving under the nonnegative branch matrices
\begin{equation}
    \mathbf{T}_x^\Delta
    =
    \begin{pmatrix}
        (u_x + w_x)^2 & v_x^2\\
        v_x^2 & (u_x - w_x)^2
    \end{pmatrix}.
    \label{eq:app-dephased-classical-branches}
\end{equation}
Their sum is column-stochastic by trace preservation of \(\mathcal{E}_0 + \mathcal{E}_1\), yielding an explicit two-state classical realization with \(\bm{\pi} = (1, 0)^\top\). The population transfer matrix \(\mathbf{T}_0^\Delta - \mathbf{T}_1^\Delta/3\) is real symmetric (hence has a real spectrum), with off-diagonal entry \(a^2\tau^2 + O(\tau^4)\) and diagonal difference \(-2\tau^2/3 + O(\tau^4)\). For small \(\tau > 0\), its two eigenvalues are distinct, positive, and visible (an eigenvector orthogonal to \(\mathbf{1}^\top\) would be proportional to \((1, -1)^\top\), requiring equal diagonal entries), so \(D_\RB = r_{\mathrm{lin}}(\vec{f}) = 2\).

\emph{Environment reset.}
More generally, resetting \(E\) to \(\rho_E^0\) after each step replaces \(\mathcal{E}_\RB\) by the rank-one map \(R \mapsto \Tr(\mathcal{E}_\RB[R])\rho_E^0\). Starting from \(\rho_E^0\) therefore collapses any repeated dynamics to the single exponential
\begin{equation}
    f_m^{\mathrm{reset}} = \lambda_{\mathrm{reset}}^m,
    \qquad
    \lambda_{\mathrm{reset}} = \Tr(\mathcal{E}_\RB[\rho_E^0]) = f_1.
    \label{eq:app-environment-reset-control}
\end{equation}

\subsection{Limits of experimental resolution}
\label{subsec:app-resolution-limits}

\emph{Uniform collapse at small \(\tau\).}
Although the exact classical memory lower bound diverges as \(1/\tau\) in \cref{thm:separation}, the contrast approaches a memoryless exponential uniformly across all sequence lengths. Since \(|\lambda_j| \le 1\) (\cref{subsec:app-visible-poles}), the mode-weight expansions in \cref{eq:ising-spectrum} give
\begin{equation}
    \sup_{m \ge 0} \bigl|f_m(\tau) - \lambda_0(\tau)^m\bigr|
    \le
    |p_0 - 1| + |p_+| + |p_-|
    =
    \frac{2\tau}{3\pi} + O(\tau^2).
    \label{eq:app-uniform-single-exponential-approximation}
\end{equation}
For sufficiently small \(\tau > 0\), \(0 < \lambda_0(\tau) < 1\) corresponds to a physical memoryless depolarizing channel approximating \(F_m(\tau)\) uniformly to error \(\tau/(3\pi) + O(\tau^2)\). In \cref{fig:nm-rb-regions}(d), the oscillatory contribution \(p_+\lambda_+^m + p_-\lambda_-^m\) has initial envelope \(2|p_+| = 2\tau/(3\pi) + O(\tau^2)\), while \(\ln\lambda_\pm = \pm i\pi\tau/2 - \tau^2/3 + O(\tau^3)\) gives period \(4/\tau\) and damping lifetime \(3/\tau^2\) gates.

\emph{Geometric lifetime floor.}
In \cref{eq:decay-lifetime-floor}, expanding \(-\ln\cos u = u^2/2 + u^4/12 + O(u^6)\) at \(u = \pi/(N - 1)\) yields \(-1/\ln\cos[\pi/(N - 1)] = 2(N - 1)^2/\pi^2 - 1/3 + O(N^{-2})\), confirming the \(O(1)\) remainder for all \(0 < |\lambda| < 1\) (unit-modulus poles have infinite lifetime). This bound is purely geometric and depends only on the pole modulus; resolving a pole from finite data also depends on its weight and the sampled lengths.

\emph{Aliasing under coarse length sampling.}
If sequence lengths are sampled on an arithmetic progression \(m = m_0 + sk\) (\(m_0 \ge 0\), stride \(s \ge 1\)), a multi-exponential contrast \(f_m = \sum_\alpha p_\alpha \lambda_\alpha^m\) becomes
\begin{equation}
    f_{m_0 + sk} = \sum_\alpha \bigl(p_\alpha \lambda_\alpha^{m_0}\bigr)\bigl(\lambda_\alpha^s\bigr)^k.
    \label{eq:app-coarse-length-aliasing}
\end{equation}
The sampled poles \(\mu_\alpha = \lambda_\alpha^s\) determine gate-level frequencies only modulo \(2\pi/s\), and distinct modes satisfying \(\lambda_\alpha^s = \lambda_\beta^s\) merge with combined weights. Sampling consecutive lengths (\(s = 1\)) over the oscillatory window eliminates this aliasing.

\section{Numerical simulations and spectral inference}
\label{sec:app-simulations}

This appendix documents the spectator-spin RB simulations of \cref{fig:pedro-model}, the blind spectral estimation and profile-\(\chi^2\) workflow shared by \cref{fig:pedro-model,fig:comparison}, the finite-sample recovery statistics across measurement budgets, and the environmental, memoryless gate-dependent, and multi-level leakage models of \cref{fig:comparison}.

\subsection{Benchmark scenarios and native-pulse compilation}
\label{subsec:app-sim-scenarios}

Our finite-sample benchmark uses the two-spin unitary \(U = e^{-i\tau H}\) of Ref.~\cite{figueroa-romeroRandomizedBenchmarkingNonMarkovian2021}, with \(H = J X_S \otimes X_E + h_x(X_S + X_E) + h_y(Y_S + Y_E)\) at \(J = 1.7\), \(h_x = 1.47\), \(h_y = -1.05\), and \(\tau = 0.029475\). For \(\rho_E = \ketbra{0}{0}\), the exact RB transfer operator \(\mathcal{E}_\RB\) has four visible simple modes: two real decays \(\lambda_1 \approx 0.997875\) and \(\lambda_2 \approx 0.988464\) (lifetimes \(470.2\) and \(86.2\) gates, weights \(p_1 \approx 0.4814\) and \(p_2 \approx 0.5513\)), and a complex-conjugate pair \(\lambda_\pm \approx 0.988642 \pm 0.105656\,i\) (modulus \(0.994272\), period \(59.0\) gates, lifetime \(174.1\) gates, weights \(p_\pm \approx -0.01634 \mp 0.00040\,i\)) with exact bound \(\DD(\lambda_+) = 30\) and ideal survival oscillation amplitude \(1.63\%\).

We simulate three scenarios across consecutive lengths \(m = 0, 1, \ldots, 1500\) (\(N_m = 1501\)) with \(K = 10\) shots per random circuit, evaluating \(40\) log-spaced sequence counts \(N_{\mathrm{seq}} \in [10, 5000]\) as nested prefixes of \(5000\) independent sequences per length across \(200\) independent experiments.

\emph{Ideal.}
We prepare \(\rho_{SE} = \ketbra{00}{00}\), apply ideal inversion, and measure \(M_{SE} = \ketbra{0}{0} \otimes \id_E\). Because \(F_0 = 1\) has zero variance and \(B = 1/2\) is exact, fits in this scenario omit \(m = 0\) and fix \(B = 1/2\).

\emph{SPAM and noisy inversion.}
We introduce \(1\%\) system preparation error, \(5\%\) thermal spectator excitation, and asymmetric readout errors \(P(1|0) = 1\%\) and \(P(0|1) = 3\%\),
\begin{equation}
    \rho_{SE} = \operatorname{diag}(0.99, 0.01) \otimes \operatorname{diag}(0.95, 0.05),
    \qquad
    M_{SE} = \operatorname{diag}(0.99, 0.03) \otimes \id_E,
    \label{eq:app-spam-boundaries}
\end{equation}
together with noisy inversion applying \(U\) after the ideal inverse gate. By \cref{subsec:app-correlated-boundaries}, this fixed joint terminal step \(\Lambda_{\mathrm{end}} = U(\cdot)U^\dagger\) leaves the classical spectral region unchanged; it reduces the oscillatory survival amplitude to \(1.38\%\) (while exposing identity-sector modes only at weight \(\sim 10^{-8}\)) and leaves the offset \(B \in [0,1]\) free across all \(m = 0,\ldots,1500\).

\emph{Gate-dependent native-pulse compilation.}
Using the same SPAM and noisy-inversion model, we compile each of the \(24\) single-qubit Cliffords into its minimal-length native pulse sequence from \(\{I, X, Y, \pm X/2, \pm Y/2\}\) following the standard superconducting decomposition of Ref.~\cite{barendsSuperconductingQuantumCircuits2014} (see also Ref.~\cite{epsteinInvestigatingLimitsRandomized2014}). Assigning an idle pulse \(I\) to the identity yields \(7\) single-pulse, \(13\) two-pulse, and \(4\) three-pulse Cliffords, with mean length \(\bar{n} = 1.875\) pulses per Clifford. A rescaled joint interaction \(U_{\mathrm{pulse}} = e^{-i(\tau/\bar{n})H}\) is applied after every native pulse (including in the compiled inverse gate) so that the average interaction time per Clifford remains \(\tau\). Evaluating the exact gate-dependent transfer operator obtained by averaging the ideal-system Clifford and pulse-compiled joint \(SE\) Pauli transfer matrices (with the compiled noisy inverse absorbed into the final contraction) shows that pulse compilation shifts the dominant oscillatory pair to \(\lambda_\pm \approx 0.987921 \pm 0.105479\,i\) (period \(59.1\) gates, lifetime \(154.2\) gates), giving a reference pole bound of \(28\).

At each length \(m\), the simulated survival estimate is the mean \(\hat{F}_m = N_{\mathrm{seq}}^{-1}\sum_{s=1}^{N_{\mathrm{seq}}} \hat{p}_{m,s}\) of empirical sequence survival fractions \(\hat{p}_{m,s} \sim \operatorname{Binomial}(K, p_{m,s})/K\), with sample standard error \(\hat{\sigma}_m = \operatorname{std}(\hat{p}_{m,\cdot})/\sqrt{N_{\mathrm{seq}}}\). Whenever \(\hat{\sigma}_m = 0\) at very small budgets (all shots returning identical outcomes), we substitute the Jeffreys binomial standard-error floor \(\sqrt{\tilde{p}(1-\tilde{p})/(K N_{\mathrm{seq}})}\) with \(\tilde{p} = (K N_{\mathrm{seq}}\hat{F}_m + 1/2)/(K N_{\mathrm{seq}} + 1)\).

\subsection{Blind spectral inference and profile-\texorpdfstring{\(\chi^2\)}{chi2} bound}
\label{subsec:app-inference-workflow}

Without assuming the microscopic noise model or mode count, we fit each measured curve \(\{\hat{F}_m, \hat{\sigma}_m\}\) at consecutive lengths \(m = m_0, m_0 + 1, \ldots, m_{\max}\) to a finite sum of real and complex-conjugate exponentials,
\begin{equation}
    F_m
    =
    B + \sum_{j=1}^{n_r} c_j \lambda_j^{m - m_0}
    + \sum_{\ell=1}^{n_c} r_\ell^{m - m_0}\Bigl[a_\ell\cos\!\bigl((m - m_0)\theta_\ell\bigr) + b_\ell\sin\!\bigl((m - m_0)\theta_\ell\bigr)\Bigr],
    \label{eq:app-fit-model}
\end{equation}
with \(\lambda_j \in [-1,1]\), \(r_\ell \in [0,1]\), and \(\theta_\ell \in (0,\pi)\). We sweep every total pole count \(P = n_r + 2n_c \in \{0, 1, \ldots, 10\}\). For each candidate pole configuration, the linear amplitudes \((B, c_j, a_\ell, b_\ell)\) are eliminated analytically by weighted least squares (clipping a free offset \(B\) to \([0,1]\) and refitting the remaining amplitudes if a bound is hit), while the nonlinear pole parameters are refined by bounded trust-region least squares. To avoid local minima, each \(P\) is initialized from multiple starts: ESPRIT~\cite{royESPRITestimationSignalParameters1989} on the half-length Hankel matrix of \(\hat{F}_m - B\) when \(B\) is fixed---or of both the raw curve (fitting \(P + 1\) poles and removing the real pole nearest \(1\)) and first differences \(\hat{F}_{m+1} - \hat{F}_m\) when \(B\) is free---supplemented by warm starts extending the \((P-1)\)-pole fit by candidate real poles \(\{-0.95, -0.5, 0, 0.5, 0.95\}\) and the \((P-2)\)-pole fit by conjugate pairs \(0.95\,e^{\pm i k\pi/6}\) (\(k = 1,\ldots,5\)). Among converged candidates, we select the model minimizing \(\mathrm{BIC} = \chi^2 + k\ln N_m\), where \(\chi^2 = \sum_m [(\hat{F}_m - F_m)/\hat{\sigma}_m]^2\) and \(k = 2P + \mathbf{1}_{\text{free } B}\) counts fitted real parameters.

Because the benchmark oscillatory lifetime (\(174.1\) gates) lies close to the \(170\)-gate geometric floor of \cref{eq:decay-lifetime-floor}, directly plugging fitted poles into \cref{eq:classical-certificate} is sensitive to damping uncertainty and ignores correlations between the real decays, offset, frequency, and damping. Instead, we evaluate a one-sided profile-\(\chi^2\) lower bound \(D_\RB^{(95)}\) within the BIC-selected model structure. If the selected fit fails to converge or contains no complex-conjugate pair, we report \(D_\RB^{(95)} = 1\). Otherwise, we first apply a heuristic pair-existence screen (\(D \ge 2\)) by dropping all conjugate pairs, refitting only the remaining real poles, and checking whether the resulting increase \(\Delta\chi^2_1 \coloneq \chi^2_{\text{real}} - \chi^2_{\min}\) exceeds the same threshold \(\tau_{0.95}\); if not, we report \(D_\RB^{(95)} = 1\). When pair existence passes, let \(D_{\mathrm{point}}\) be the largest single-pole bound among the unconstrained conjugate pairs using the exact constants \(C_D(q)\) in \cref{tab:app-classical-regions-and-slopes}. Because the \((D - 1)\)-state sectors are nested (so the global minimum \(\chi^2_{D-1}\) is nonincreasing in \(D\)), we use binary search over \(D \in [3, D_{\mathrm{point}}]\) to test the constraint \(|\Im\lambda_\ell| \le C_{D-1}(q)(1 - \Re\lambda_\ell)\) jointly on all conjugate pairs via the smooth polar reparameterization \(r_\ell = \tilde{r}_\ell\, r_{\max}(\theta_\ell)\) with \(\tilde{r}_\ell \in (0,1]\) and
\begin{equation}
    r_{\max}(\theta)
    \coloneq
    \frac{1}{\max\bigl(1,\; \cos\theta + C_{D-1}(q)^{-1}\sin\theta\bigr)},
    \label{eq:app-sector-rmax}
\end{equation}
refitting all poles and linear amplitudes from the projected unconstrained solution. Whenever the constrained fit converges with \(\Delta\chi^2_{D-1} \coloneq \chi^2_{D-1} - \chi^2_{\min} > \tau_{0.95}\), the \((D - 1)\)-state sector is rejected, and \(D_\RB^{(95)}\) is the largest \(D\) so certified.

For a one-sided test of a single scalar boundary constraint (an active pair's slope crossing \(C_{D-1}(q)\)), the asymptotic null distribution of \(\Delta\chi^2\) is the boundary-constrained mixture \(\tfrac{1}{2}\chi^2_0 + \tfrac{1}{2}\chi^2_1\), whose \(95\%\) quantile is \(\tau_{0.95} = z_{0.95}^2 \approx 2.71\), where \(z_{0.95} \approx 1.645\) is the \(95\)th percentile of the standard normal distribution. This calibration targets a single active conjugate pair conditioned on the BIC-selected mode structure and local optimization around the unconstrained fit; it omits multi-pair look-elsewhere corrections and model-selection uncertainty, and therefore serves as a practical finite-sample bound rather than a worst-case frequentist exclusion over arbitrary classical models.

\subsection{Recovery statistics and sampling efficiency}
\label{subsec:app-sim-results}

\Cref{tab:app-pedro-stats} reports the distribution of \(D_\RB^{(95)}\) across all \(200\) independent experiments at representative sequence budgets, including the \(5\)th percentile (\(Q_{05}\), a conservative single-run benchmark), median and IQR, unresolved rate (\(D_\RB^{(95)} = 1\)), dominant four-mode BIC selection rate, and reference-bound exceedance rate (\(D_\RB^{(95)} > D_{\mathrm{ref}}\), with \(D_{\mathrm{ref}} = 30\) for ideal and SPAM, and \(28\) for the gate-dependent model).

\begin{table}[t]
    \caption{Finite-sample recovery statistics for \(D_\RB^{(95)}\) across \(200\) independent simulated experiments (\(m = 0,\ldots,1500\), \(10\) shots per sequence) in \cref{fig:pedro-model}. Shown are the \(5\)th percentile (\(Q_{05}\)), median and interquartile range (IQR), percentage of unresolved runs (\(D_\RB^{(95)} = 1\)), percentage selecting the dominant \(4\)-mode structure, and reference-bound exceedance percentage exceeding the analytic reference pole bound (\(D_{\mathrm{ref}} = 30\) for ideal/SPAM; \(28\) for gate-dependent).}
    \label{tab:app-pedro-stats}
    \footnotesize
    \renewcommand{\arraystretch}{1.08}
    \begin{tabular*}{\textwidth}{@{\extracolsep{\fill}}rccccc@{\hspace{1em}}ccccc@{\hspace{1em}}ccccc@{}}
        \hline\hline
        & \multicolumn{5}{c}{Ideal (\(D_{\mathrm{ref}} = 30\))} & \multicolumn{5}{c}{SPAM + noisy inv. (\(D_{\mathrm{ref}} = 30\))} & \multicolumn{5}{c}{SPAM + gate dep. (\(D_{\mathrm{ref}} = 28\))} \\
        \(N_{\mathrm{seq}}\) & \(Q_{05}\) & Med. [IQR] & Unres. & 4-mode & \(>30\) & \(Q_{05}\) & Med. [IQR] & Unres. & 4-mode & \(>30\) & \(Q_{05}\) & Med. [IQR] & Unres. & 4-mode & \(>28\) \\
        & & & (\%) & (\%) & (\%) & & & (\%) & (\%) & (\%) & & & (\%) & (\%) & (\%) \\
        \hline
\(42\) & \(1\) & \(16\) [\(1, 24\)] & \(28.0\) & \(63.5\) & \(10.0\) & \(1\) & \(1\) [\(1, 2\)] & \(74.0\) & \(21.0\) & \(4.0\) & \(1\) & \(1\) [\(1, 8\)] & \(70.5\) & \(26.5\) & \(4.0\) \\
\(68\) & \(1\) & \(20\) [\(14, 26\)] & \(8.5\) & \(86.5\) & \(9.5\) & \(1\) & \(14\) [\(1, 23\)] & \(38.5\) & \(56.0\) & \(8.5\) & \(1\) & \(14\) [\(1, 22\)] & \(36.0\) & \(56.0\) & \(8.5\) \\
\(93\) & \(9\) & \(21\) [\(16, 26\)] & \(2.0\) & \(96.0\) & \(11.0\) & \(1\) & \(19\) [\(13, 25\)] & \(16.5\) & \(78.5\) & \(11.0\) & \(1\) & \(18\) [\(10, 23\)] & \(15.5\) & \(79.0\) & \(10.0\) \\
\(206\) & \(17\) & \(24\) [\(22, 26\)] & \(0.0\) & \(100.0\) & \(4.0\) & \(16\) & \(24\) [\(20, 27\)] & \(0.5\) & \(96.0\) & \(5.5\) & \(15\) & \(23\) [\(20, 25\)] & \(0.5\) & \(98.5\) & \(8.0\) \\
\(537\) & \(23\) & \(26\) [\(24, 27\)] & \(0.0\) & \(100.0\) & \(4.5\) & \(21\) & \(26\) [\(24, 28\)] & \(0.0\) & \(100.0\) & \(5.0\) & \(20\) & \(25\) [\(23, 26\)] & \(0.0\) & \(99.0\) & \(5.5\) \\
\(1016\) & \(25\) & \(27\) [\(26, 28\)] & \(0.0\) & \(100.0\) & \(2.0\) & \(23\) & \(27\) [\(25, 28\)] & \(0.0\) & \(99.5\) & \(3.5\) & \(22\) & \(25\) [\(24, 27\)] & \(0.0\) & \(98.5\) & \(5.0\) \\
\(1922\) & \(26\) & \(28\) [\(27, 29\)] & \(0.0\) & \(99.5\) & \(2.5\) & \(25\) & \(28\) [\(27, 29\)] & \(0.0\) & \(99.5\) & \(4.0\) & \(24\) & \(26\) [\(25, 27\)] & \(0.0\) & \(90.5\) & \(4.0\) \\
\(5000\) & \(28\) & \(29\) [\(28, 29\)] & \(0.0\) & \(100.0\) & \(0.0\) & \(27\) & \(29\) [\(28, 29\)] & \(0.0\) & \(99.5\) & \(2.0\) & \(25\) & \(27\) [\(26, 27\)] & \(0.0\) & \(68.5\) & \(3.0\)%
 \\
        \hline\hline
    \end{tabular*}
\end{table}

\Cref{tab:app-pedro-stats} shows that as the dominant four-mode structure becomes resolved, the reference-bound exceedance rate generally decreases with sequence count. At small budgets (\(N_{\mathrm{seq}} = 42\)--\(93\)), BIC frequently merges the two real modes into one, biasing the fitted oscillatory radius upward and pushing exceedance to \(8.5\%\)--\(11.0\%\). Once BIC reliably resolves all four dominant modes (\(N_{\mathrm{seq}} \ge 206\), \(\ge 96\%\) four-mode rate), exceedance drops to \(4.0\%\) (ideal) and \(5.5\%\) (SPAM) at \(N_{\mathrm{seq}} = 206\), falling to \(0.0\%\) and \(2.0\%\) at \(N_{\mathrm{seq}} = 5000\). In the gate-dependent scenario, exceedance sits at \(8.0\%\) for \(N_{\mathrm{seq}} = 206\) before falling to \(5.5\%\)--\(3.0\%\) for \(N_{\mathrm{seq}} \ge 537\), where higher precision also begins resolving weak additional gate-dependent modes (reducing the four-mode selection rate from \(98.5\%\) at \(N_{\mathrm{seq}} = 1016\) to \(68.5\%\) at \(5000\)).

The lower quantiles also demonstrate that substantial classical memory separations are certified well below the \(5000\)-sequence budget used in \cref{fig:pedro-model}(c) to map asymptotic convergence toward \(D_{\mathrm{ref}} = 30\). Already at \(N_{\mathrm{seq}} = 206\), \(95\%\) of independent runs certify \(D_\RB^{(95)} \ge 15\)--\(17\) across all three scenarios (medians \(23\)--\(24\)), rising to \(5\)th percentiles of \(20\)--\(23\) at \(N_{\mathrm{seq}} = 537\) and \(25\)--\(28\) at \(N_{\mathrm{seq}} = 5000\). Moreover, at a fixed total shot budget \(N_{\mathrm{shots}} = K N_{\mathrm{seq}}\) per length, the estimator variance \(\operatorname{Var}(\hat{F}_m) = \bigl\{\mathbb{E}[p_{m,s}(1 - p_{m,s})] + K\operatorname{Var}(p_{m,s})\bigr\} / N_{\mathrm{shots}}\) is minimized by single-shot sampling (\(K = 1\), as used in \cref{fig:comparison}) whenever circuits can be drawn independently~\cite{granadeAcceleratedRandomizedBenchmarking2015}. Keeping consecutive spacing (\(s = 1\)) only across the oscillatory window (\(m \lesssim 350\)) while coarsening the slowly decaying real-mode tail likewise reduces the circuit count without reintroducing aliasing (\cref{subsec:app-resolution-limits}).

\subsection{Comparison across noise models}
\label{subsec:app-comparison-models}

We analyze the nine noise models plotted in \cref{fig:comparison} together with an environment-reset control, using ideal preparation, inversion, and readout on consecutive lengths \(m = 1,\ldots,1500\). Exact visible mode counts \(r_{\mathrm{lin}}\) retain modes with residue magnitude above \(10^{-10}\). For each model we compute the exact survival sequence \(F_m\) and simulate \(200\) independent single-shot experiments of \(N_{\mathrm{seq}} = 20{,}000\) random circuits per length via exact binomial draws \(\hat{F}_m \sim \operatorname{Binomial}(N_{\mathrm{seq}}, F_m)/N_{\mathrm{seq}}\) (exact for single-shot RB, since averaging Bernoulli outcomes across independent circuits has marginal success probability \(F_m\)), using the sample binomial standard error \(\hat{\sigma}_m = \sqrt{\hat{F}_m(1 - \hat{F}_m)/N_{\mathrm{seq}}}\) with the Jeffreys floor of \cref{subsec:app-sim-scenarios} whenever \(\hat{\sigma}_m = 0\). Each experiment is analyzed by the blind workflow of \cref{subsec:app-inference-workflow}, fixing \(B = 1/2\) for the trace-preserving single-qubit models and leaving \(B \in [0,1]\) free for the leakage models (where the stationary \(\lambda = 1\) mode is included in the reported mode count \(\hat{r}\)).

\emph{Spectator decoherence and reset.}
Starting from the two-spin unitary \(U = e^{-i\tau H}\) of \cref{subsec:app-sim-scenarios} with \(\rho_E = \ketbra{0}{0}\), we append either post-interaction environmental \(Z\)-dephasing, \(\Delta_\kappa[\rho_E] = (1 - \kappa/2)\rho_E + (\kappa/2) Z_E \rho_E Z_E\) (which damps off-diagonal coherences by \(1 - \kappa\), with \(\Delta_1 = \Delta_Z\)), or an unconditional reset \(\rho_E \mapsto \ketbra{0}{0}\) after every gate. Coherent evolution (\(\kappa = 0\)) reproduces the four-mode spectrum and \(\DD = 30\) of \cref{subsec:app-sim-scenarios}. Partial dephasing at \(\kappa = 0.05\) (\(2.5\%\) \(Z\)-flip probability per step) shifts the oscillatory pair to \(\lambda_\pm \approx 0.963934 \pm 0.099903\,i\) (period \(60.8\) gates, lifetime \(31.9\) gates, slope \(t_{\lambda_+} = 2.770 > \cot(\pi/9) = 2.747\), giving \(\DD = 10\)) alongside two real modes \(\lambda_1 \approx 0.993310\) (weight \(1.0235\)) and \(\lambda_2 \approx 0.943354\) (weight \(0.0095\), lifetime \(17.2\) gates). Complete dephasing (\(\kappa = 1\)) removes the complex pair, leaving two real decays \(\lambda_1 \approx 0.992886\) and \(\lambda_2 \approx 0.988925\) (\(r_{\mathrm{lin}} = 2\), \(D_{\mathrm{pole}} = 1\)), and unconditional reset reduces the curve to a single exponential \(\lambda \approx 0.993073\) (\(r_{\mathrm{lin}} = D_{\mathrm{pole}} = 1\)).

\emph{Memoryless gate-dependent errors.}
For a memoryless single-qubit gate-dependent model assigning a \(3\times 3\) Bloch map \(R_c\) to each Clifford \(C_c \in \mathsf{C}_1\) (with ideal Bloch rotation \(R_c^{(0)}\)), ideal preparation and readout give \(F_m = \tfrac{1}{2} + \tfrac{1}{2}\mathbf{v}_L^\top \mathcal{E}_{\mathrm{gd}}^m \mathbf{v}_R\)~\cite{wallmanRandomizedBenchmarkingGatedependent2018,merkelRandomizedBenchmarkingConvolution2021}, where
\begin{equation}
    \mathcal{E}_{\mathrm{gd}}
    \coloneq
    \frac{1}{|\mathsf{C}_1|} \sum_{c \in \mathsf{C}_1} R_c^{(0)} \otimes R_c,
    \qquad
    \mathbf{v}_R = \hat{z} \otimes \hat{z},
    \qquad
    \mathbf{v}_L = \sum_{\alpha \in \{x,y,z\}} \hat{\alpha} \otimes \hat{\alpha}.
    \label{eq:app-gd-transfer}
\end{equation}
We examine three instances. First, compiling each Clifford into the native pulse set of \cref{subsec:app-sim-scenarios} (\(\bar{n} = 1.875\)) and applying the local error \(U_{\mathrm{loc}} = \exp[-i(\tau/\bar{n})(h_x X + h_y Y)]\) (\(h_x = 1.47\), \(h_y = -1.05\)) after every pulse yields one slow real decay (\(\lambda_1 \approx 0.996272\)) plus eight rapidly decaying transients (\(|\lambda| \le 0.0112\), lifetimes \(\le 0.22\) gates). Second, scaling the rotation angle of every nonidentity native pulse in the same compilation by \(1.1\) (\(10\%\) pulse over-rotation) yields one dominant real decay (\(\lambda_1 \approx 0.976699\)) plus seven transients (\(|\lambda| \le 0.0391\), lifetimes \(\le 0.31\) gates). Third, applying a \(Z\) error after the \(20\) non-Pauli Cliffords together with uniform \(1\%\) depolarization (\(\eta = 0.99\)) produces an exact visible spectrum consisting solely of the purely imaginary pair \(\lambda_\pm = \pm i\eta/3 = \pm 0.33\,i\) (period \(4\), lifetime \(0.90\) gates), with \(F_m = \tfrac{1}{2} + \tfrac{1}{2}(\eta/3)^m[\cos(\pi m/2) - \sin(\pi m/2)]\). This sequence is reproduced identically by the two-state transfer matrix \(\mathbf{T} = \tfrac{\eta}{3}\left(\begin{smallmatrix}0 & -1\\ 1 & 0\end{smallmatrix}\right)\) with \(\bm{\pi} = (0,1)^\top\); its signed column budgets in \cref{lem:admissible-classical-transfer} are \(\eta/3 = 0.33 \le 1\) and \(\eta = 0.99 \le 1\), guaranteeing a physical classical RB realization and proving \(D_\RB = r_{\mathrm{lin}} = 2\) with zero excess classical cost. We expect this rapid transient decay to be generic for weak memoryless gate-dependent errors. Without an environment to carry phase across gates, small gate-to-gate error variations quickly average out under Clifford randomization~\cite{wallmanRandomizedBenchmarkingGatedependent2018,merkelRandomizedBenchmarkingConvolution2021,helsenGeneralFrameworkRandomized2022}, leaving any non-dominant modes far below the lifetime floor of \cref{eq:decay-lifetime-floor}.

\begin{table}[t]
    \caption{Exact spectral benchmarks and finite-shot recovery statistics across the nine models plotted in \cref{fig:comparison} and the environment-reset control (\(200\) independent single-shot experiments per model, \(20{,}000\) sequences per length, \(m = 1,\ldots,1500\)). Shown are the exact visible mode count \(r_{\mathrm{lin}}\) (residue threshold \(10^{-10}\)), the exact single-pole sector bound \(D_{\mathrm{pole}}\) (evaluated with the signed-RB constants of \cref{tab:app-classical-regions-and-slopes}, which coincide with the nonnegative stochastic bound for all \(D \ge 5\)), the \(5\)th percentile (\(Q_{05}\)) and median [IQR] of \(D_\RB^{(95)}\), the median [IQR] BIC-selected mode count \(\hat{r}\), and the empirical percentage of runs exceeding the reference bound \(\max(r_{\mathrm{lin}}, D_{\mathrm{pole}})\).}
    \label{tab:app-comparison-stats}
    \footnotesize
    \renewcommand{\arraystretch}{1.08}
    \begin{tabular*}{\textwidth}{@{\extracolsep{\fill}}lcccccc@{}}
        \hline\hline
        Model & \(r_{\mathrm{lin}}\) & \(D_{\mathrm{pole}}\) & \(Q_{05}\) & \(D_\RB^{(95)}\) med. [IQR] & \(\hat{r}\) med. [IQR] & Over (\%) \\
        \hline
Spectator: coherent & \(4\) & \(30\) & \(27\) & \(29\) [\(28, 29\)] & \(4\) [\(4, 4\)] & \(0.5\) \\
Spectator: \(5\%\) \(Z\)-dephasing & \(4\) & \(10\) & \(9\) & \(10\) [\(9, 10\)] & \(3\) [\(3, 3\)] & \(21.5\) \\
Spectator: complete \(Z\)-dephasing & \(2\) & \(1\) & \(1\) & \(1\) [\(1, 1\)] & \(1\) [\(1, 1\)] & \(0.5\) \\
Spectator: reset & \(1\) & \(1\) & \(1\) & \(1\) [\(1, 1\)] & \(1\) [\(1, 1\)] & \(0.5\) \\
\hline
Gate dep.: pulse-compiled local \(H\) & \(9\) & \(2\) & \(1\) & \(1\) [\(1, 1\)] & \(1\) [\(1, 1\)] & \(0.0\) \\
Gate dep.: \(10\%\) pulse over-rotation & \(8\) & \(2\) & \(1\) & \(1\) [\(1, 1\)] & \(1\) [\(1, 1\)] & \(0.0\) \\
Gate dep.: non-Pauli Clifford \(Z\) error & \(2\) & \(2\) & \(2\) & \(2\) [\(2, 2\)] & \(2\) [\(2, 2\)] & \(1.0\) \\
\hline
Leakage: \(1\) level & \(3\) & \(1\) & \(1\) & \(1\) [\(1, 1\)] & \(3\) [\(3, 3\)] & \(0.0\) \\
Leakage: \(2\) levels (coherent) & \(6\) & \(28\) & \(1\) & \(18.5\) [\(13, 23\)] & \(5\) [\(5, 5\)] & \(6.0\) \\
Leakage: \(2\) levels (incoherent) & \(4\) & \(1\) & \(1\) & \(1\) [\(1, 1\)] & \(4\) [\(4, 4\)] & \(0.0\)%
 \\
        \hline\hline
    \end{tabular*}
\end{table}

\emph{Multi-level leakage.}
We couple the computational qubit \(\mathcal{H}_C = \operatorname{span}\{\ket{0},\ket{1}\}\) to \(d_L \in \{1,2\}\) leakage levels \(\mathcal{H}_L = \operatorname{span}\{\ket{2},\ldots,\ket{d_{\mathrm{tot}}-1}\}\) (\(d_{\mathrm{tot}} = 2 + d_L\)) under \(U_{d_{\mathrm{tot}}} = e^{-i\tau_L H_{d_{\mathrm{tot}}}}\) at \(\tau_L = 0.1\), where \(H_{d_{\mathrm{tot}}}\) is the leading \(d_{\mathrm{tot}}\times d_{\mathrm{tot}}\) submatrix of
\begin{equation}
    H_4
    =
    \begin{pmatrix}
        0 & 0 & 0 & 0\\
        0 & 0 & 1 & 0\\
        0 & 1 & 0.05 & 0.3\\
        0 & 0 & 0.3 & -0.05
    \end{pmatrix}.
    \label{eq:app-leakage-hamiltonian}
\end{equation}
To eliminate phase-convention artifacts between \(\mathcal{H}_C\) and \(\mathcal{H}_L\), we twirl over the \(48\)-element phase-balanced \(\mathrm{SU}(2)\) Clifford lift \(\{(\pm U/\sqrt{\det U}) \oplus \id_{d_L} : U \in \mathsf{C}_1\}\). This average projects computational--leakage cross-coherences strictly to zero and reduces the traceless computational block to a scalar decay \(\alpha_C \in \mathbb{R}\), decomposing the survival probability \(F_m = \Tr[\ketbra{0}{0}\,\mathcal{E}_L^{\circ m}[\ketbra{0}{0}]]\) as \(F_m = \tfrac{1}{2}\alpha_C^m + \tfrac{1}{2}\Tr[\Pi_C\,\mathcal{T}_{\mathrm{inv}}^{\circ m}[\Pi_C/2]]\), where \(\Pi_C = \ketbra{0}{0} + \ketbra{1}{1}\) and \(\mathcal{T}_{\mathrm{inv}}\) is a CPTP map on the \((1 + d_L^2)\)-dimensional invariant space \(\mathbb{C}(\Pi_C/2) \oplus \mathcal{L}(\mathcal{H}_L)\). For single-level leakage (\(d_L = 1\)) and incoherent two-level leakage (\(d_L = 2\) followed by pinching onto \(\{\Pi_C, \ketbra{2}{2}, \ketbra{3}{3}\}\)), \(\mathcal{H}_L\) carries no internal coherence; the full twirled superoperator preserves the diagonal basis \(\{\ketbra{i}{i}\}_{i=0}^{d_{\mathrm{tot}}-1}\) and restricts to a doubly stochastic \(d_{\mathrm{tot}}\times d_{\mathrm{tot}}\) Markov matrix \(P_{d_{\mathrm{tot}}}\) satisfying \(F_m = (P_{d_{\mathrm{tot}}}^m)_{00}\) (symmetric because \(H_4\) is real symmetric so \(U_{d_{\mathrm{tot}}} = U_{d_{\mathrm{tot}}}^\top\)), yielding strictly real decays (\(r_{\mathrm{lin}} = 3\) and \(4\), \(D_{\mathrm{pole}} = 1\)). For coherent two-level leakage (\(d_L = 2\) without pinching), the \(\ketbra{2}{3}\) coherence inside \(\mathcal{H}_L\) is untouched by the computational twirl, and the \(5\)-dimensional channel \(\mathcal{T}_{\mathrm{inv}}\) produces a conjugate pair \(\lambda_L^\pm \approx 0.993213 \pm 0.060140\,i\) (period \(103.9\) gates, lifetime \(200.8\) gates, survival oscillation amplitude \(0.33\%\)) alongside \(\lambda = 1\) (weight \(1/4\)), \(\alpha_C \approx 0.995009\) (weight \(1/2\)), and two real population decays (\(0.995261\), weight \(0.0116\); \(0.989688\), weight \(0.2417\); \(r_{\mathrm{lin}} = 6\)). Although leakage levels do not form a tensor-factor environment, any \(N\)-state classical Markovian population-exchange realization \(F_m = \mathbf{c}^\top P^m \bm{\pi}\) (\(P \ge 0\), \(\mathbf{1}^\top P = \mathbf{1}^\top\), \(\bm{\pi} \ge 0\), \(\mathbf{1}^\top \bm{\pi} = 1\), \(0 \le \mathbf{c} \le 1\)) has all visible poles inside \(\Theta_N\). Because \(t_{\lambda_L^+} = 8.861 > \cot(\pi/27) = 8.556\), this certifies \(N \ge 28\) classical states; our blind single-qubit bound \(D_\RB^{(95)}\) uses the signed-RB constants \(C_D(1/3)\) (which are slightly more conservative than \(\cot(\pi/D)\) for \(D \le 4\) and coincide with the nonnegative-stochastic boundary \(\Theta_D\) for all \(D \ge 5\)).

\emph{Finite-shot recovery statistics.}
\Cref{tab:app-comparison-stats} summarizes the exact benchmarks and finite-shot distributions across all ten models. Every non-oscillatory and memoryless gate-dependent model keeps reference-bound exceedance at \(\le 1.0\%\). For the pulse-compiled local Hamiltonian and \(10\%\) over-rotation models, the exact single-pole sector bound (\(D_{\mathrm{pole}} = 2\)) never exceeds the visible mode count \(r_{\mathrm{lin}}\) and the rapid transients decay below statistical visibility after \(m = 1\) (yielding \(\hat{r} = 1\) and \(D_\RB^{(95)} = 1\)), whereas the non-Pauli \(Z\) error admits the explicit two-state classical realization \(D_\RB = r_{\mathrm{lin}} = 2\) above. Two finite-sample effects explain the remaining discrepancies between the exact bounds and recovered distributions. First, for \(5\%\) spectator \(Z\)-dephasing, BIC drops the weak fourth real mode (\(\lambda_2 \approx 0.9434\), weight \(0.0095\)) in \(199/200\) trials (\(\hat{r} = 3\)); omitting this fast real component slightly biases the fitted oscillatory radius upward, pushing \(D_\RB^{(95)}\) to \(11\)--\(12\) in \(21.5\%\) of runs. Second, for coherent two-level leakage, the recovered median \(D_\RB^{(95)} = 18.5\) (IQR \(13\)--\(23\), \(Q_{05} = 1\)) lies well below the exact \(28\) because the \(0.33\%\) survival oscillation amplitude is five times weaker than that of the coherent spectator (\(1.63\%\)) and comparable to the per-length binomial standard error (\(\approx 0.31\%\)), leaving \(18\%\) of runs unresolved and widening the conservative profile-\(\chi^2\) lower bound; at the same time, BIC merges the weak real decay (\(0.995261\), weight \(0.0116\)) into the nearly degenerate computational decay (\(\alpha_C \approx 0.995009\)), selecting \(\hat{r} = 5\) in \(64\%\) of trials.

\twocolumngrid

\bibliography{references}

\end{document}